\documentclass[11pt,letterpaper]{article}
\usepackage[T1]{fontenc}
\usepackage{lmodern}
\usepackage{amsmath,amssymb,amsthm}
\usepackage{microtype}
\usepackage{xcolor}
\usepackage{etoolbox}
\usepackage[colorlinks=true,allcolors=blue,linktoc=page,
            bookmarksnumbered=true]{hyperref}

\allowdisplaybreaks[2]
\newtheorem{theorem}{Theorem}[section]
\newtheorem{lemma}[theorem]{Lemma}
\newtheorem{proposition}[theorem]{Proposition}
\newtheorem{corollary}[theorem]{Corollary}
\numberwithin{equation}{section}

\makeatletter
\renewcommand{\section}{\@startsection{section}{1}{\z@}
  {-3.5ex \@plus -1ex \@minus -.2ex}{2.3ex \@plus .2ex}
  {\normalfont\large\bfseries}}
\renewcommand{\subsection}{\@startsection{subsection}{2}{\z@}
  {-3.25ex \@plus -1ex \@minus -.2ex}{1.5ex \@plus .2ex}
  {\normalfont\normalsize\bfseries}}
\renewcommand{\@dotsep}{10000}
\def\ps@preprint{
  \let\@oddhead\@empty\let\@evenhead\@empty
  \def\@oddfoot{\hfil\normalfont\normalsize--\,\thepage\,--\hfil}
  \let\@evenfoot\@oddfoot}
\makeatother
\AtBeginEnvironment{thebibliography}{\small}

\newcommand*{\PaperAuthor}{
  \texorpdfstring{Zhe-fei Yu\textsuperscript{1},\quad Peng-Xiang Hao\textsuperscript{2,*}}
                 {Zhe-fei Yu and Peng-Xiang Hao}}
\newcommand{\PaperInstitute}{
  \textsuperscript{1}\,Kavli Institute for Theoretical Sciences (KITS), University of Chinese Academy of Sciences, Beijing 100190, China\\[3pt]
  \textsuperscript{2}\,Hetao Institute of Mathematics and Interdisciplinary Sciences, Futian Bonded Area, Shenzhen 518045, China}
\newcommand*{\PaperEmail}{\textsuperscript{*}Corresponding author:\,\href{mailto:pxhao@himis-sz.cn}{pxhao@himis-sz.cn}}
\newcommand*{\PaperTitle}{Arbitrarily large primary gaps in generic bosonic chiral algebras}
\title{\PaperTitle}
\author{\PaperAuthor}
\date{}
\hypersetup{pdftitle={\PaperTitle},pdfauthor={\PaperAuthor},
            pdfsubject={Vertex operator algebras and conformal field theory}}

\renewcommand{\maketitle}{
  \thispagestyle{empty}
  \vspace*{0.99in}
  \begingroup
    \raggedright\sffamily\LARGE\bfseries
    \noindent Arbitrarily large primary gaps in
    generic bosonic chiral algebras\par
  \endgroup
  \vspace{28pt}\hrule height 1.5pt
  \ifx\PaperAuthor\empty
    \vspace{45pt}
  \else
    \vspace{27pt}
    {\raggedright\noindent\sffamily\bfseries\PaperAuthor\par}
    \ifx\PaperInstitute\empty\else
      \vspace{5pt}{\raggedright\small\itshape\noindent\PaperInstitute\par}
    \fi
    \ifx\PaperEmail\empty\else
      \vspace{6pt}{\raggedright\small\ttfamily\noindent\PaperEmail\par}
    \fi
    \vspace{32pt}
  \fi
}
\renewenvironment{abstract}
  {\par\normalsize\noindent\textsc{Abstract:}\enspace\ignorespaces}
  {\par}

\begin{document}
\pagenumbering{Alph}
\maketitle
\begin{abstract}
How many spins must one check before concluding that the stress tensor generates the entire chiral algebra? We show that no finite cutoff suffices for simple bosonic vertex operator algebras with finite-dimensional graded pieces, even in families that vary with the central charge. For every integer $s\geq9$ and every real $c>1$ we construct an algebra whose first Virasoro primary outside the vacuum module has weight $s$. At fixed $s$ all mode coefficients are rational in $c$ in a common graded basis and are regular throughout $c>1$. This gives counterexamples to the spin-eight bound in this algebraic setting. We construct sphere correlators by prescribing finite expansions at degenerations of pointed spheres. The key step is to prove that at each weight the same finite space of intermediate states suffices for every number of insertions. At $s=9$ an independent five-point calculation detects a nonzero primary whose exchange coefficient in the identical four-point function vanishes. The vacuum characters have zero radius of convergence. The bound remains open for finitely strongly generated algebras and for chiral algebras of compact unitary conformal field theories.
\end{abstract}
\clearpage

\pagenumbering{roman}
\noindent\rule{\textwidth}{0.4pt}\par
\tableofcontents
\par\vspace{1.25em}\hrule height 0.4pt
\clearpage
\pagenumbering{arabic}

\section{Introduction}\label{intro}

Suppose that in a two-dimensional conformal field theory (CFT) we have examined all holomorphic fields through spin eight. Every one of them can be written in terms of the stress tensor $T$, its derivatives and their normal products. Could the first independent current appear at spin nine? More generally, is there any finite cutoff beyond which we can stop looking?

This is a practical issue in the search for CFTs with only Virasoro symmetry. In coupled minimal models, conformal perturbation theory can test which low-spin currents remain holomorphic at an infrared fixed point \cite{AB,ABtwo}. A universal bound on the spin of the first extra current would turn a finite calculation into a test of the entire chiral algebra, provided the fixed point obeys the hypotheses of the bound. We ask how far one can get using the chiral algebra alone.

A holomorphic current of spin $s$ has conformal weights $(s,0)$. Derivatives and normal products of $T$ already supply fields of arbitrarily high spin. The relevant gap ends where a new Virasoro family first enters the chiral algebra. We prove that this gap can be arbitrarily large at any fixed $c>1$. The examples vary continuously with $c$, but their state counts grow too fast for a finite thermal trace.

\paragraph{Why spin eight?}
In Zamolodchikov's $\mathcal W_3$ algebra a single spin-three current extends the Virasoro algebra \cite{Zam,BS}. One can look for other extensions by choosing the spins of the generators and imposing the Jacobi identities on their operator product expansions (OPEs) \cite{BF,KW}. Blumenhagen et al.~\cite{BF}, for instance, treated a single extra generator through spin eight. Bowcock related the mode constraints to crossing of four-point functions of quasi-primary fields \cite{Bow}. Such calculations are powerful when the list of generators is known.

There is also a structural reason for the number eight. In the reductive classical limit studied by Bowcock and Watts \cite{BW}, a distinguished $\mathfrak{sl}_2$ subalgebra of a finite-dimensional Lie algebra determines the spins. For the principal embedding in $E_8$ the spins are $2,8,12,14,18,20,24,30$ \cite{BW}. For the general construction of principal $\mathcal W$-algebras see ref.~\cite{Arakawa}. The spin-two generator is $T$ and the first extra one has spin eight.

Antunes, Gon\c{c}alves and Lage \cite{AGL} derived bounds from Jacobi identities for specified generator content. In section~5.4 they conjectured that in a generic bosonic chiral algebra with extended symmetry the first extra current has spin at most eight. Section~7 asks whether a finite system of mixed correlators can give such a bound even when the number of generators is unrestricted. The question concerns algebras that deform with the central charge. An isolated solution at one special charge would leave it unanswered.

\paragraph{What varies in the family?}
Two known examples help separate the issues. The singlet algebras of Adamovi\'{c} have first extra primary weight $2p-1$ at $c=1-6(p-1)^2/p$ for integers $p\geq2$ (theorems 3.1 and 3.2 of ref.~\cite{Adam}). Increasing the gap along this sequence also changes $c$. We will be able to choose the gap and $c$ independently.

It also matters what it means to generate an algebra. A \emph{strong} generating set spans the algebra by derivatives and iterated normal products, while ordinary vertex algebra generation allows all OPE coefficients. Linshaw's universal two-parameter $\mathcal W_\infty$ illustrates the difference \cite{Lin}. The fields of weights two and three generate it as a vertex algebra, yet a minimal strong generating set has a field at every integer weight starting at two. Thus even an infinite set of strong generators can start at very low spin. We allow arbitrary relations among normal products, without the freeness assumption used in the Poincar\'e--Birkhoff--Witt description of ref.~\cite{DSK}.

\paragraph{Setting and result.}
Let $V=\bigoplus_{m\geq0}V_m$ be a simple bosonic vertex operator algebra (VOA) of CFT type. Here $V_m$ is the finite-dimensional $L_0$ eigenspace of weight $m$ and $V_0=\mathbb C\mathbf 1$. The conformal vector $\omega$ corresponds to $T$. Write $\operatorname{Vir}(\omega)$ for the subalgebra it generates. The \emph{primary gap} is the least positive $m$ for which $V_m$ contains a state outside $\operatorname{Vir}(\omega)_m$. In our construction the new space at that first weight is spanned by a Virasoro primary $W$, so $L_nW=0$ for $n>0$.

We use \emph{generic} in the following coefficientwise sense. At fixed gap $s$ the family is defined over $\mathbb C(c)$. In one graded basis every mode coefficient is a rational function of $c$, and all are regular on a common open interval of real charges. The interval in our construction is the whole of $c>1$. Ref.~\cite{AGL} discusses deformability and exceptional values of $c$ in its introduction and footnote~11. With infinitely many coefficients we specify the common domain explicitly. We make no claim that the union of all pole sets is discrete in the full complex plane.

\begin{theorem}[Primary gap]\label{main}
For every integer $s\geq 9$ the construction below gives a family $V(s,c)$, defined in particular for all real $c>1$, of simple bosonic VOAs with a nondegenerate invariant symmetric bilinear form. It has $V_0=\mathbb C\mathbf 1$, $V_1=0$ and finite-dimensional graded pieces. Its first additional primary $W$ satisfies
\[
 V_m=\operatorname{Vir}(\omega)_m\quad(0\leq m<s),\qquad
 V_s=\operatorname{Vir}(\omega)_s\oplus\mathbb C W .
\]
The physical two-point coefficient of $W$ is one. In a common graded basis the mode coefficients are rational in $c$ and have no poles on $\mathbb C\setminus(-\infty,1]$. The power series $\sum_m\dim V_m\,q^m$ has radius zero.
\end{theorem}

The equality $V_m=\operatorname{Vir}(\omega)_m$ for $m<s$ explains the link with strong generation. Every derivative or normal product formed from lower weights stays in the Virasoro vacuum module. Hence a homogeneous strong generating set must contain a new field at weight $s$. Given any finite cutoff, we can choose $s$ above it while keeping $c$ fixed. In the other direction, fixing $s$ gives a family over the entire interval $c>1$.

The last sentence of the theorem limits the physical conclusion. Each $V_m$ is finite dimensional, but the sum of their thermal contributions diverges at every positive temperature. These algebras cannot occur in a compact unitary CFT with finite thermal trace. They also require infinitely many strong generators. A spin-eight bound under either additional hypothesis, or under the sole requirement of positive radius of convergence, remains open.

\paragraph{Strategy.}
We start from sphere correlation functions, following the general approach of Gaberdiel and Goddard \cite{GG}. The geometric formulation of vertex operators relates composition to sewing pointed spheres \cite{Huang}. Roitman gives a reconstruction from compatible spaces of rational functions (theorem 4.1 of ref.~\cite{RoitmanG}). Here we must construct the functions and control the number of states needed to sew them.

When the marked points split into two groups, the expansion around the resulting node records the states exchanged between the groups. We prescribe only a finite initial segment of this expansion, called a \emph{jet}. The number of prescribed coefficients depends on the weights on the two sides. We show that the two orders of sewing at a pair of nodes agree and that the compatible jets extend to a global correlator. This solves an interpolation problem for each number of marked points.

A different problem arises when the number of points grows. Place all possible lists of insertions on the two sides of a cut and extract the coefficient of an intermediate primary weight $p$, subtracting descendants of lower primaries. This gives a matrix whose rows and columns run over lists of \emph{all} lengths and their expansion coefficients. Its rank measures how many independent primary states are needed at $p$. Bounding the rank separately at each length would still allow infinitely many such states.

We prove that a finite collection of short lists controls the whole matrix. The key step is to show that a relation among their projections persists when the opposite list is arbitrarily long. This gives a single finite-dimensional primary space at each weight and determines channels beyond the prescribed jets. It is useful to distinguish three quantities from the outset. They are the weight propagated at a node, the order to which we prescribe the expansion and the number of independent primaries.

\begin{center}
\small
\renewcommand{\arraystretch}{1.13}
\begin{tabular*}{\linewidth}{@{\extracolsep{\fill}}ll@{}}
\hline
Symbol & Role in a cut of the sphere \\
\hline
$s,\ p,\ k$ & First extra weight, exchanged primary weight, descendant level \\
$p+k$ & Total weight propagated at the node \\
$w_h=e^{h-s}$ & Auxiliary cost of an external primary of weight $h\geq s$ \\
$H_I$ & First order left unspecified at the split $I|I^c$ \\
$E_p,\ P_p$ & Basic labels and their dual, for $p>s$ \\
$U_p,\ r_p$ & Full primary space and its dimension, the joint rank \\
\hline
\end{tabular*}
\end{center}

Sections~\ref{interpol} and~\ref{channels} give the geometric and Virasoro ingredients. Sections~\ref{labels} and~\ref{rankssec} prove the joint rank bound, and sections~\ref{recon} and~\ref{parameter} reconstruct the VOA in a common basis. For a concrete illustration one can go directly to section~\ref{example}. At $s=9$, a weight-ten primary can have zero exchange coefficient in the four-point function of $W$ and still pair nontrivially with another field. Appendix~\ref{five} detects this pairing by an independent five-point calculation at $c=26$.

\section{Weighted interpolation on pointed spheres}\label{interpol}

When a sphere splits into two components, we will prescribe the first few coefficients of the expansion in the parameter that smooths the node. We need to know how many coefficients can be prescribed in \emph{every} channel at once. This section gives a choice of orders for which compatible boundary data always extend. Section~\ref{channels} will explain how to obtain such data from Virasoro modules.

Fix $s\geq 9$. To a label of integer conformal weight $h\geq s$ assign an auxiliary \emph{cost} $w_h=\exp(h-s)$. For a list $A$ of labels let $w(A)$ be the sum of their costs. The vacuum has cost zero. Only the conformal weights enter the transformation law of a correlator. The costs will tell us in which order to construct the correlators and where to truncate their expansions.

Let $X=\overline M_{0,n}$ be the moduli space of stable $n$-pointed rational curves, with $n\geq 4$ \cite{Knudsen,Keel}. The line $\psi_i$ has fiber the cotangent line at the $i$th marking. We use the same symbol for its class, with tensor products written additively. A boundary divisor $D_I$ describes a node separating the markings into $I$ and $I^c$. Stability requires at least two markings on each side. In the reduced boundary $D=\sum_I D_I$ we count each unordered split $I|I^c$ once. For external weights $h_i\geq s$ put $x_i=w_{h_i}$ and $X_I=\sum_{i\in I}x_i$. Define
\begin{equation}\label{length}
 \mathcal L=\sum_i h_i\psi_i,\quad m_I=\min(X_I,X_{I^c}),\quad
 H_I=\lceil s+\log m_I\rceil,\quad Z=\sum_I H_I D_I .
\end{equation}
A correlator of these weights will be a section of $\mathcal L$. If $t=0$ is a local equation for $D_I$, restriction to $H_I D_I$ records this section modulo $t^{H_I}$, that is, from order zero through order $H_I-1$. We call this truncation a \emph{jet}. Prescribing it for every split amounts to prescribing the restriction to $Z$, subject to the compatibility at intersections described below.

Why take the smaller cost $m_I$? For an integer $p\geq s$, the condition $p<H_I$ is equivalent to $w_p<m_I$. Thus a primary of weight $p$ in the jet costs strictly less than \emph{either} group of external fields. Replacing either group by that primary lowers the total cost, as required for the induction in section~\ref{rankssec}. A sum of two or more costs cannot equal a single cost, by transcendence of $e$. For example, four fields of weight $s$ have $m_I=2$ for every split, so $H_I=s+1$. The jet includes weight $s$ and stops just before weight $s+1$.

For nonnegative tensor powers of the cotangent lines, higher cohomology vanishes by proposition 1 of ref.~\cite{Pan}. Polishchuk and Rains give a quadratic presentation of the multigraded algebra of their sections (theorem A of ref.~\cite{PR}). Here the kernel of restriction to $Z$ is the sheaf associated to $\mathcal L-Z$. We need vanishing after this additional twist, with a different multiplicity $H_I$ allowed at each boundary divisor.

\begin{lemma}[Weighted interpolation]\label{interpolate}
For every $j>0$, $H^j(X,\mathcal L-Z)=0$. Every section of $\mathcal L$ on $Z$ extends to $X$. A linear extension can be chosen equivariantly for permutations preserving the weights.
\end{lemma}

\begin{proof}
We will apply Kodaira vanishing. The cotangent lines are globally generated by Kapranov's construction \cite{Kap}, hence nef, meaning that their degree on every complete curve is nonnegative. The log canonical class $\kappa=K_X+D=\sum_i\psi_i-D$ is very ample (lemma 2.5 and corollary 2.7 of ref.~\cite{KT}). We use the pullback formulas for forgetting a marking and gluing two components, in particular lemmas 1.2 and 1.4 of ref.~\cite{AC}. The identity for $\kappa$ follows by forgetting one marking at a time. It remains to prove ampleness of the integral class
\begin{equation}\label{integral}
 A=\mathcal L-Z-K_X=\sum_i(h_i-1)\psi_i-\sum_I(H_I-2)D_I .
\end{equation}

The coefficients in \eqref{integral} can be arbitrarily large. We first remove their logarithmic dependence on the costs by subtracting a nef class. To build this class, retain a subset $S$ of at least three markings and pull back the log canonical class along the map forgetting all other markings. The result is
\[
 \kappa_S=\sum_{i\in S}\psi_i-
 \sum_{I:\,I\cap S\ne\varnothing,\ I^c\cap S\ne\varnothing}D_I .
\]
A split with at least two retained markings on each side comes from the boundary of the smaller moduli space. A split with just one retained marking on one side occurs in the pullback formula for that cotangent line. For two retained markings the displayed expression vanishes by
\begin{equation}\label{pairpsi}
 \psi_i+\psi_j=\sum_{I:\,i|j}D_I ,
\end{equation}
where $i|j$ means that the split separates $i,j$. This identity follows by writing the cotangent formulas with a common third marking. Set $\kappa_S=0$ also for $|S|\leq 1$.

To average over subsets, fix $u>0$ and include each $i$ in $S$ independently with probability $1-e^{-u x_i}$. The class
\[
 B=\int_0^\infty \mathbb E[\kappa_S] e^{-u}\frac{du}{u}
\]
is a nonnegative linear combination of finitely many nef classes. The integral converges since the probability of retaining at least two markings is $O(u^2)$ near zero. To obtain a term $\psi_i$ we must retain $i$ and at least one other marking. To obtain a term $-D_I$ we must retain at least one marking on each side of the split. Thus, with $T=\sum_i x_i$, the coefficients of $\psi_i$ and $-D_I$ in $B$ are respectively $F(x_i,T-x_i)$ and $F(X_I,T-X_I)$, where
\begin{equation}\label{frullani}
 F(a,b)=\int_0^\infty e^{-u}(1-e^{-au})(1-e^{-bu})\frac{du}{u}
 =\log\frac{(1+a)(1+b)}{1+a+b}.
\end{equation}
For $m=\min(a,b)$ this gives $m/2\leq \exp F(a,b)\leq m+1$. In particular the boundary coefficient approximates $\log m_I$ with an error bounded independently of the number of markings.

At a marking, $x_i$ can be larger than the sum of all the other costs. We account for this case by subtracting from $A$ both $B$ and the nef class $\sum_i\log(x_i/\min(x_i,T-x_i))\psi_i$. Write the remainder as $Q=\sum_i d_i\psi_i-\sum_I d_I D_I$. Then $d_i=s-1+\log m-F(a,b)$ with $(a,b)=(x_i,T-x_i)$ and $m\geq1$. Similarly $d_I=s-2+\log m-F(a,b)$ plus a rounding error in $[0,1)$, now with $(a,b)=(X_I,T-X_I)$ and $m\geq2$. All $d_i$ and $d_I$ therefore lie in one interval
\begin{equation}\label{range}
 [\alpha,\beta]=[s-2-\log(3/2),\ s-1+\log 2].
\end{equation}

The useful feature of \eqref{range} is that $4\alpha-3\beta=s-5-\log(81/2)>0$. We claim that $Q$ is nef whenever its coefficients lie in a positive interval with $4\alpha\geq3\beta$. First consider a complete irreducible curve not contained in $D$. Each $\psi_i$ is nef and each $D_I$ has nonnegative intersection with this curve. Thus the degree of $Q$ is at least that of $\alpha\sum_i\psi_i-\beta D$. Summing \eqref{pairpsi} over pairs expresses the latter class as
\[
 \sum_I\left(\alpha\frac{|I|\,|I^c|}{n-1}-\beta\right)D_I .
\]
Each coefficient is nonnegative since $|I|\,|I^c|/(n-1)\geq4/3$ for a stable split.

For a curve contained in $D_I$, the self-intersection of $D_I$ requires a separate argument. Identify $D_I$ with the product of the two pointed moduli spaces, with new markings $*,*'$ at the node. In local branch coordinates $u,v$ the smoothing has equation $uv=t$. Modulo $t^2$, a change of $u,v$ multiplies $t$ by the product of the two linear terms. Thus the conormal line is the tensor product of the cotangent lines at $*,*'$, and
\begin{equation}\label{selfint}
 D_I|_{D_I}=-\psi_*-\psi_{*'} ,
\end{equation}
where pullbacks from the two factors are implicit. Restriction to a fixed branch gives the formula in lemma 1.4 of ref.~\cite{AC}.

Each other boundary meeting $D_I$ restricts to a boundary on exactly one factor. Thus $Q|_{D_I}$ is a sum of pullbacks of classes of the same form on smaller spaces. Crucially, \eqref{selfint} turns the coefficient of $-D_I$ into the coefficient $d_I$ of each new cotangent line. All coefficients still lie in $[\alpha,\beta]$. Induction down to $\overline M_{0,3}$ proves nefness on every boundary curve, including curves whose projection to one factor is constant.

The strict margin in \eqref{range} is where we use $s\geq9$. Its minimum is $4-\log(81/2)>0$ at $s=9$. Choose $0<\epsilon<\min(\alpha,4\alpha-3\beta)$. Subtracting $\epsilon\kappa$ from $Q$ shifts the interval to $[\alpha-\epsilon,\beta-\epsilon]$, for which the same nefness argument applies. Restoring the two nef classes subtracted earlier shows that $A-\epsilon\kappa$ is nef. Hence $A$ is ample. Since $A$ is integral, Kodaira vanishing \cite{Kod} applies to $K_X+A=\mathcal L-Z$. The restriction exact sequence gives surjectivity on sections, and averaging a linear right inverse over the weight-preserving permutations gives equivariance.
\end{proof}

\paragraph{Jets and corners.}
We now specify exactly what the jets must agree on. A section on $Z$ is a collection of sections on the individual $H_I D_I$ agreeing on every pairwise intersection. Indeed, in completed normal crossing coordinates the individual ideals are $(t_i^{H_i})$ and the union is defined by their product. Each monomial surviving modulo the product occurs in at least one truncation. Pairwise agreement fixes its coefficient independently of the truncation used. Faithful flatness of completion gives the same gluing statement before completion. In particular, no new condition arises at an intersection of three or more components.

For two nodes with smoothing parameters $t,r$ and jet lengths $H,K$, the intersection is defined by $(t^H,r^K)$. We must compare the entire rectangle of coefficients $t^i r^j$ with $0\leq i<H$ and $0\leq j<K$. Restricting to the reduced intersection would test only the constant term. Since this thickened intersection is a complete intersection, it has no embedded associated primes. It therefore suffices to compare regular sections at the generic points of its components, retaining the full quotient by $(t^H,r^K)$. For three markings there is no boundary, and we take the restriction map to have zero target.

\section{Virasoro channels before reconstruction}\label{channels}

The interpolation lemma reduces the existence problem to a compatibility problem. Given primary amplitudes on two spheres, we must fill in all Virasoro descendants up to a prescribed order. At a curve with two nodes, the two ways of doing so must give the same coefficients throughout the rectangle of section~\ref{interpol}.

For a given rational, $C_2$-cofinite VOA with one-dimensional weight-zero space, Damiolini, Gibney and Tarasca prove factorization of coinvariants at a node (theorem 7.0.1 of ref.~\cite{DGT}). Gui establishes analytic convergence of sewing for $C_2$-cofinite VOAs \cite{Gui}. Damiolini, Gibney and Krashen relate smoothings of nodal curves to the mode transition algebras of a given VOA \cite{DGK}. Our input at this stage consists only of primary tensors on spheres. We do not yet have a VOA. We work with formal power series, use only finitely many coefficients at a time and derive the required compatibility from Virasoro Ward identities.

\subsection{Sphere functions and the two normalizations}

A basic sphere function $F$ is a rational differential of degree $h_i$ at each marking $i$. It is multilinear in the primary labels, symmetric under simultaneous permutations of labels and positions, and covariant under projective transformations. On a smooth sphere it can have poles only at collisions. For stable configurations we require a section of $\mathcal L$ on the compactified space. The empty function is one, positive-weight one-point functions vanish and two-point functions have the usual covariant form. A vacuum insertion is forgotten.

Consider a split into two groups of marked points. In this section $X=(x_i)$ and $Y=(y_j)$ denote lists of positions on the two components, with the node at infinity in each coordinate. In particular $x_i$ now denotes a position. Write $h(X)=\sum_{i\in X}h_i$ for the total conformal weight of a list. On the smoothed sphere put the points at $tx_i$ and $1/y_j$. Expressing $F$ in the cotangent frames $dx_i,dy_j$ gives
\begin{equation}\label{cut}
 C(t;X,Y)=t^{h(X)}\prod_{j\in Y}(-y_j^{-2})^{h_j}
 F(tx_i,1/y_j).
\end{equation}
The prefactors are the Jacobians of the two changes of coordinate. A collision pole of $F$ can thus be consistent with regularity of $C$ at $t=0$. In these frames the exponent of $t$ records the total weight transmitted through the node. Write $C_m=[t^m]C$. We require no negative powers, vacuum propagation $C_0=F(X)F(Y)$ and $C_1=0$. For a linear combination of amplitudes the vacuum prescription is extended linearly.

We distinguish the normalization in \eqref{cut} from the usual one for fields at infinity. A \emph{physical} insertion of weight $p$ at infinity uses the limit with multiplier $z^{2p}$. The cotangent frame in the local coordinate $1/z$ supplies the additional sign $\epsilon_p=(-1)^p$. Thus a physical two-point matrix $g_p$ corresponds to the \emph{geometric} form $b_p=\epsilon_p g_p$. For example, applying \eqref{cut} to two singletons of weight $p$ gives $t^p(1-txy)^{-2p} b_p$. We write $\widehat\Pi_p$ for the geometric primary coefficient and $\Pi_p=\epsilon_p\widehat\Pi_p$ for the physical one. The sign is fixed by the highest weight $p$ and stays the same at every descendant level.

For $p>0$ let $M_p$ be the Verma module of highest weight $p$. For $p=0$ take the vacuum module $M_0$ with $L_{-1}|0\rangle=0$. Let $G_{p,k}$ be the contravariant Gram matrix at level $k$, normalized by $\langle p|p\rangle=1$ and $L_i^*=L_{-i}$. On the vacuum module we use partitions without parts one. The sewing argument assumes these matrices are invertible. Section~\ref{parameter} checks the common domain in $c$ where this holds.

\subsection{Ward identities and sewn descendants}

To sew a primary channel we must know the amplitudes of its descendants. These are determined by inserting the stress tensor $T$ and taking residues. We use the sphere Ward identity \cite{BPZ}, allowing for earlier stress-tensor insertions. Let $\delta_i$ delete an insertion of $T$ at $x_i$. For a vector field $f(x)\partial_x$ regular at the points of $X$, set
\begin{equation}\label{ward}
 \mathcal D_f^X=\sum_{i\in X}(f(x_i)\partial_i+h_i f'(x_i))
 +\frac{c}{12}\sum_{i:\,T} f'''(x_i)\delta_i .
\end{equation}
Here $\partial_i=\partial/\partial x_i$ and an insertion of $T$ has $h_i=2$. The deletion term acts on the collection of functions indexed by subsets of the existing stress tensors. Write $D_j^X=\mathcal D_{x^{j+1}}^X$ and $\mathcal W_X(u)=\mathcal D_{1/(u-x)}^X$. The latter inserts $T(u)$. In particular the third derivative in \eqref{ward} gives the fourth-order pole with coefficient $c/2$ at each existing $T$.

Successive insertions commute as rational functions at distinct points. To check this, put $d_u^x=(u-x)^{-1}\partial_x+h_x(u-x)^{-2}$ and $d_u=\sum_x d_u^x$. The terms without deletion cancel by $[d_u,d_v]+d_u^v(d_v)-d_v^u(d_u)=0$, where the last two operators act on coefficients and $h_u=h_v=2$. For each old stress tensor at $x$, the expression
\[
 (d_u^x+d_u^v)(v-x)^{-4}=\frac{2}{(u-x)^2(v-x)^2(u-v)^2}
\]
is symmetric in $u,v$. The remaining deletion terms pair under exchange, including the direct contraction between the two new insertions. Projective covariance follows since the transformed simple-pole vector field differs from the required one by a global vector field, which annihilates the original differential. Taking nested contours in these rational functions gives the Virasoro commutators with the specified central term.

On a component with node at infinity, let $\lambda_X(v)$ denote the amplitude with $v\in M_p$ at the node. Once $\lambda_X(|p\rangle)$ is fixed, stress-tensor residues in the local coordinate $1/x$ define $\lambda_X$ on every descendant with the same normalization. Moving the contour from the node to the finite insertions gives
\begin{equation}\label{move}
 \lambda_X(L_{-j}v)=D_j^X\lambda_X(v)\ (j>0),\quad
 \lambda_X(L_i v)=D_{-i}^X\lambda_X(v)\ (i=0,1).
\end{equation}
For instance, the vector field for $L_{-j}$ at the node becomes $-x^{j+1}\partial_x$ in the finite coordinate, and moving the contour cancels the minus sign. The contour commutators give the negative-mode reorderings. For $i=0,1$ the identities hold first on the highest vector by homogeneity and translation, then on descendants by commuting past negative modes. In the vacuum channel $D_1^X$ annihilates the node-free amplitude by projective covariance, so the prescription descends to the vacuum quotient.

We will also need the amplitude with one additional $T(u)$ left at a finite position. Separating its finite poles from its polynomial part gives
\begin{equation}\label{polynomial}
 \lambda_{X,T(u)}(v)=\mathcal W_X(u)\lambda_X(v)
       +\sum_{j\geq2}u^{j-2}\lambda_X(L_jv).
\end{equation}
The first term accounts for all finite principal parts. At infinity, $T(u)=u^{-4}T(1/u)$ gives the displayed polynomial from the action of the positive modes on $v$. For fixed $v$ only finitely many of these modes contribute.

The remaining step is to contract matching descendants on the two components. Let $\Omega_{p,k}$ be the inverse tensor of $G_{p,k}$, set to zero for $k<0$. In a Poincar\'e--Birkhoff--Witt (PBW) basis of ordered Virasoro descendants it is $\sum_{I,J}(G_{p,k}^{-1})_{IJ}|I\rangle\otimes|J\rangle$. Contravariance gives the transfer identity
\begin{equation}\label{transfer}
 (L_{-j}\otimes 1)\Omega_{p,k-j}=(1\otimes L_j)\Omega_{p,k}\qquad(j>0).
\end{equation}
For a separated primary tensor $H=\lambda_X(|p\rangle)\mu_Y(|p\rangle)$, with $\mu_Y$ defined like $\lambda_X$ on the other sphere, define the sewn channel
\begin{equation}\label{sew}
 S_p(H)=\sum_{k\geq0}t^{p+k}(\lambda_X\otimes\mu_Y)\Omega_{p,k}.
\end{equation}
Extend $S_p$ linearly. Its leading term is $t^p H$. At order $t^m$ the channel contributes precisely the descendants at level $m-p$ if $m\geq p$. This inverse Gram contraction is the level expansion of a Virasoro conformal block, as in eqs.~(2.5) and (3.2) of ref.~\cite{CCY}. For the four-point recursion and its extension to more insertions see refs.~\cite{ZamRec,CCY}.

The separation into factors does not assume a finite space of intermediate primaries. At any fixed order in \eqref{cut} and for fixed lists, the coefficient is a finite sum of products of functions of $X$ and functions of $Y$. Indeed, apart from single-side factors, the only denominators are powers of $1-tx_i y_j$. Their expansions have this property coefficient by coefficient, and the Ward operators preserve it. Choosing linearly independent factors on each side ensures that linear covariance identities on either side hold for its individual factors.

\begin{lemma}[Ward compatibility]\label{wardlemma}
Sewing commutes with insertion of a stress tensor on either component and with descendant residues at a marked point away from the sewing node.
\end{lemma}

\begin{proof}
We check that inserting $T$ before or after sewing gives the same function. First insert $T(tu)$ on the smoothed sphere in \eqref{cut} and multiply by $t^2$ to use the inner frame. The global Ward identity gives
\begin{equation}\label{wardsew}
 C_{+T_X(u)}=\mathcal W_X(u)C+\sum_{j\geq2} t^j u^{j-2}D_j^Y C .
\end{equation}
The first term comes from the inner insertions. On the outer component inversion gives the vector field $t^2y^3/(1-tuy)$. At an old outer stress tensor the deletion coefficient is $(c/2)t^2/(1-tuy)^4$. Expanding both expressions gives the two parts of \eqref{ward} with the powers of $t,u$ in \eqref{wardsew}.

Now insert $T(u)$ on the inner component of \eqref{sew} using \eqref{polynomial}. In its polynomial part transfer each $L_j$ to $L_{-j}$ on the outer component by \eqref{transfer}, then use \eqref{move}. The level drops from $k$ to $k-j$, leaving a factor $t^j$. This reproduces \eqref{wardsew}. Inversion exchanges the components.

Repeat for any finite number of stress tensors and take the required residues at the marked points. In the coordinate $u=x_i+\epsilon$, the coefficient of $\epsilon^{j-2}$ carries $t^2 t^{j-2}=t^j$, exactly the extra weight of an $L_{-j}$ descendant. Thus computing these residues through a given order never requires a higher jet.
\end{proof}

\subsection{The inverse operation and corners}

Sewing constructs the series $C$ from primary tensors. To invert this operation we must separate the primary at weight $p$ from the descendants of lower primaries contributing to the same power $t^p$. We first check that the procedure is independent of the markings used to fix projective frames, which we call anchors. In the coordinates of \eqref{cut}, projective covariance gives
\begin{equation}\label{anchors}
 D_0^X C=D_0^Y C=t\partial_t C,\quad
 D_{-1}^X C=t D_1^Y C,\quad D_{-1}^Y C=t D_1^X C .
\end{equation}
Each channel \eqref{sew} satisfies these equations separately. For instance, by \eqref{move} the operator $D_{-1}^X$ acts by $L_1$ at the node. Equation~\eqref{transfer} turns it into $L_{-1}$ on the other side with one factor of $t$. Hence subtracting an entire channel preserves \eqref{anchors}.

The first translation identity integrates to $X\mapsto X+a$, $Y\mapsto Y/(1+taY)$ with the corresponding Jacobians. The second exchanges $X$ and $Y$ in this rule. Independent dilations $X\mapsto bX$, $Y\mapsto dY$, $t\mapsto t/(bd)$ give the factor $b^{-h(X)}d^{-h(Y)}$. These changes suffice locally. At a general point of the divisor, a transition between adapted projective frames preserving the two sides has a matrix with invertible diagonal entries, upper right entry in $(t)$ and regular lower left entry. Triangular factorization decomposes it into the transformations just described. Exchange of sides follows from inversion. The argument works modulo any power of $t$.

For example, send $tx_a,tx_b,1/y_c,1/y_d$ to $0,t',\infty,1$, respectively. The change of coordinate and the new parameter are
\[
 z'=\frac{y_d-y_c}{1-tx_a y_d}\frac{z-tx_a}{1-y_c z},\qquad
 \frac{t'}{t}=\frac{(y_d-y_c)(x_b-x_a)}{(1-tx_a y_d)(1-tx_b y_c)} .
\]
For distinct anchors on each component the ratio $t'/t$ is a unit, so the truncation order is unchanged. When computing the Jacobians at the markings we first hold the group parameters fixed, and only then substitute their values in terms of the anchors.

Suppose we have subtracted the channels starting below weight $p$ and the remainder is $t^p H_p+O(t^{p+1})$. In the translation identities of \eqref{anchors}, the explicit factor $t$ moves the right sides to the next order. Thus $H_p$ is translation invariant on each component. The dilation identities give weight $p$ at each node, so $H_p$ is a primary tensor. At $p=0$ we use the vacuum prescription and at $p=1$ the prescribed zero. Since $S_p(H_p)$ starts with $t^p H_p$, its subtraction raises the order. This proves the unique decomposition
\begin{equation}\label{strip}
 C=\sum_{p\geq0}S_p(H_p),\qquad H_p=\widehat\Pi_p C .
\end{equation}
For example, if one side consists of a single primary of weight $p$, its entire Taylor series comes from one channel. Indeed its translated state in the test module is $\sum_{k\geq0}x^k L_{-1}^k|p\rangle/k!$. Pairing against PBW vectors using \eqref{move} recovers its Taylor coefficients. An empty side transmits only the vacuum.

We must still show that extracting a primary at one node preserves regularity at a second node. At a generic point of any further boundary on one component, keep the first node at infinity. Write the points of the cluster away from that node as $a+rv_i$, keeping one exterior marking as an anchor. Here $r$ smooths the second node independently of $t$. The polynomial vector fields in \eqref{move} are regular near $a$. In normalized cluster coordinates the contribution of the cluster to the action of a regular vector field $f$ is
\begin{equation}\label{regular}
 f(a)\partial_a+\sum_{j\geq0}r^j\frac{f^{(j+1)}(a)}{(j+1)!}D_j^v .
\end{equation}
Taylor expansion in $r$ gives \eqref{regular} before fixing the frame. In particular the term $f(a)\partial_a$ must be kept until the operator has acted, even if the final frame fixes $a$. In the central term, deletion of an inner $T$ supplies the factor $r^2$ needed for the same formula. Only nonnegative powers of $r$ occur and there is no $r$-derivative. Hence every ideal $(r^k)$ is preserved.

For vacuum propagation at the second node the constant term is a product of node-free amplitudes. It is independent of $a$, and $D_0^v$ annihilates the cluster factor. The only possible new contribution at order one involves $D_1^v$ on that factor and vanishes by projective covariance. Applying this observation at each subtraction in \eqref{strip} shows that the first extraction preserves the vacuum and zero first level at the second node. In particular its constant term in $r$ is the vacuum expectation of the second cluster times the same extraction with that cluster forgotten.

This calculation also controls every higher order. At each subtraction the lower channels are regular in $r$ by induction, and \eqref{regular} preserves regularity as well as any prescribed truncation. The argument applies equally to a jet built by sewing two component functions. It covers the generic point of every further boundary, since we can choose the cluster disjoint from the first node and keep a marking on the other side. This suffices globally. A single thickened boundary is Cohen--Macaulay, so sections of its invertible sheaves extend uniquely across subsets of codimension at least two by the depth criterion. On the reduced component the same argument gives regularity of the extracted tensors with a new primary marking.

\begin{proposition}[Compatible cuts]\label{commute}
For two compatible distinct edges, the two primary extractions commute. If two independently prescribed jets reduce to the same three-component primary tensors in their common rectangle of orders, the jets agree on the thickened intersection.
\end{proposition}

\begin{proof}
A generic curve with two compatible nodes has three components. Orient the splits so that $X$ and $Y$ are the disjoint end clusters and write $Z=(z_i)$ for the markings on the middle sphere. Set $I_Z=\prod_i(-z_i^{-2})^{h_i}$, with the same convention for other lists. In the middle coordinate the two clusters are $tX$ and $1/(rY)$. To compare the two orders of sewing we need both the same frames for the primaries and the same action on their descendants. We start with the common differential
\[
 J=t^{h(X)}r^{-h(Y)}I_Y F(tX,Z,1/(rY)).
\]
Indeed $d(1/(r y))/dy=-r^{-1}y^{-2}$. Direct substitution in \eqref{cut} and inversion of the whole sphere give
\[
 J=r^{h(Y)}I_Z C(t;X,Z^{-1}\sqcup rY)
   =t^{h(X)}C(r;Y,tX\sqcup Z).
\]
Here $Z^{-1}$ is the list of reciprocals and $\sqcup$ joins two lists. The two expressions put the $X$ and $Y$ cuts first, respectively. In particular the outer cluster transmits the vacuum at order $r^0$.

Suppose the primary weights on the $X$ and $Y$ ends are $p$ and $q$. Write $p_0,p_\infty$ for physical insertions of weight $p$ at zero and infinity, and similarly for $q$. In the two orders the second cut requires the respective changes of frame
\[
 r^{h(Y)}I_Z F(p_\infty,Z^{-1},rY)=\epsilon_p C(r;Y,Z\sqcup p_0),
\]
\[
 t^{h(X)}F(q_\infty,tX,Z)=\epsilon_q I_Z C(t;X,Z^{-1}\sqcup q_0).
\]
The entry at zero on the outer side of $C$ is understood as a limit in \eqref{cut}. Its inversion Jacobian combines with the physical limit to give the indicated sign. These identities hold for the separated factors of primary tensors, before choosing any space of intermediate states.

Let $M$ be the middle factor in physical frames. Each use of a geometric primary coefficient introduces $\epsilon_p$ or $\epsilon_q$ relative to the physical one. Suppressing the identical end factors and any physical contractions, the two orders thus give
\[
 \epsilon_q M(p_0,Z,q_\infty),\qquad
 \epsilon_p I_Z M(q_0,Z^{-1},p_\infty).
\]
They coincide because inversion of the middle sphere gives
\[
 M(p_0,Z,q_\infty)=\epsilon_p\epsilon_q I_Z M(q_0,Z^{-1},p_\infty).
\]
We next check that equality persists at every descendant level. For the order starting at the $X$ end put
\[
 A=F(p_\infty,Z^{-1},rY),\qquad C_r=C(r;Y,Z\sqcup p_0).
\]
For $j\geq1$ define the operator on the middle markings by
\[
 \mathcal B_j^Z=\sum_{z\in Z}
 \big(-z^{1-j}\partial_z+(j-1)h_z z^{-j}\big).
\]
Take all external insertions to be primary for the moment. Transforming a mode at the first node from the inverted frame gives
\begin{equation}\label{middlemode}
 r^{h(Y)}I_Z D_j^{Z^{-1}\sqcup rY} A
   =\epsilon_p\big(\mathcal B_j^Z+r^jD_j^Y\big)C_r .
\end{equation}
The operator on the left acts before the coordinates are specialized. Under $w=1/z$ the vector field $w^{j+1}\partial_w$ becomes $-z^{1-j}\partial_z$. Differentiating the cotangent factors supplies the weight term in $\mathcal B_j^Z$. On the $Y$ cluster the change $w=ry$ turns the same field into $r^j y^{j+1}\partial_y$. This explains the second term in \eqref{middlemode} and why it can only raise the order in $r$.

The identity continues to hold with old stress tensors if each operator includes the deletion term of \eqref{ward}. Indeed the third derivative of $-z^{1-j}$ is $j(j^2-1)z^{-j-2}$. On the scaled component the third derivative supplies $r^{j-2}$ and deletion of the weight-two insertion supplies $r^2$. Hence the central term there also carries $r^j$.

To identify the right side of \eqref{middlemode} with the descendant at zero, first take $j=1$ and allow $z_p$ to vary before setting it to zero. Equation~\eqref{anchors} gives
\[
 \big(-D_{-1}^Z+rD_1^Y\big)C_r
 =\left.\partial_{z_p} C(r;Y,Z\sqcup p_{z_p})\right|_{z_p=0}.
\]
For $j\geq2$, insert $T(u)$ on the middle component and take the coefficient of $u^{j-2}$ at $z_p=0$. The finite poles at $Z$ give $\mathcal B_j^Z$. The other component contributes $r^jD_j^Y$ by \eqref{wardsew}. This is precisely the action in \eqref{middlemode}. Inversion exchanges the local coordinates $z$ and $1/z$ at the nodes, so the sign remains the one fixed on the primary line.

To see how this calculation iterates, let $M(v,u;Z)$ denote the middle amplitude with
$v\in M_p$ at zero and $u\in M_q$ at infinity, defined by nested
Ward residues. For every $j\geq 1$,
\[
 M(L_{-j}v,u;Z)=\mathcal B_j^Z M(v,u;Z)+M(v,L_j u;Z).
\]
For $j=1$ this is the translation identity. For $j\geq 2$ take
the coefficient of $\zeta^{j-2}$ after insertion of $T(\zeta)$.
The principal part at zero has only negative powers even when $v$
is a descendant. The poles at $Z$ give the first term and the
polynomial part from infinity gives the second. Put
\[
 \mathcal S_v(r)=\sum_{b\geq0} r^{q+b}
 (M(v,\cdot;Z)\otimes\lambda_Y)\Omega_{q,b}.
\]
This series sews the $Y$ end while leaving $v$ arbitrary at the first node. Moving $L_j$ across the inverse tensor by \eqref{transfer} and using \eqref{move} gives
\[
 \mathcal S_{L_{-j}v}(r)=(\mathcal B_j^Z+r^jD_j^Y)\mathcal S_v(r).
\]
This holds for arbitrary $v$, so it iterates in the prescribed PBW
order. The action of $L_j$ on the full descendant at infinity
includes the central terms. The argument also works on the vacuum
quotient and preserves the ideal $(r^K)$ for every $K$.

For several modes, keep the stress tensors at distinct points until all Ward identities have been applied. Take nested residues in two disjoint discs around the nodes of the middle sphere. Contours from different discs can be interchanged with the nesting inside each disc fixed. The common Ward function includes the contractions between the discs. By Lemma~\ref{wardlemma} this gives the two orders of inserting the inverse tensors $\Omega_{p,a}$ and $\Omega_{q,b}$ for all levels $a,b$.

We can now compare two independently constructed jets, without assuming an amplitude on the smoothed sphere. Equation~\eqref{middlemode} preserves each ideal $(r^K)$, and the reversed calculation preserves each $(t^H)$. A three-component tensor at $(p,q)$ first contributes at $t^p r^q$ with the frame identification above. Every descendant term increases at least one exponent and decreases neither. Hence no tensor outside the rectangle can affect a coefficient inside it. Equality of the primary tensors inside the rectangle gives equality of the full jets modulo $(t^H,r^K)$.

Conversely, start with a given double expansion. The regularity and vacuum checks above permit \eqref{strip} in either order. The forward map is triangular with invertible diagonal, so a discrepancy of least total degree between the two inverses would survive at that bidegree after sewing. There is no such discrepancy. Denoting the end clusters by $A,B$ and identifying the middle frames by inversion, we obtain the physical extraction identity
\begin{equation}\label{exchange}
 \Pi_p^A\Pi_q^B F=\Pi_q^B\Pi_p^A F .
\end{equation}
\end{proof}

For coincident cuts there is only one propagation. If two complementary clusters are projected successively, the second operation faces a singleton and gives zero at unequal weights. At equal weights the coefficient is counted once. Incompatible splits have disjoint boundary divisors and require no comparison in a common smoothing chart.

\paragraph{A check at level two.}
Take $p=9$, $q=10$, $c=26$ and a primary $B$ of weight eleven. Normalize the three-point block by $\langle 10|B(1)|9\rangle=1$. Commuting the positive mode to the right or the negative mode to the left gives, respectively,
\[
 \begin{aligned}
 \langle 10|L_2 B(1)L_{-2}|9\rangle
 &=21\cdot21+(4\cdot9+13)\\
 &=19\cdot23+(4\cdot10+13)=490 .
 \end{aligned}
\]
The two expressions include the same central term $c/2$. Checking the value as well as equality of the two orders detects a simultaneous omission of that term. This is a test of a normalized Virasoro block, independent of which three-point couplings are chosen below.

\section{Choosing the primary labels}\label{labels}

At a fixed weight $p$, a single space of intermediate primaries must suffice for every cut, including cuts of spheres with arbitrarily many markings. We first identify a finite collection of data at weight $p$. In section~\ref{rankssec} we will show that even a cut with many markings on both sides factors through these data.

\subsection{Finite spaces fixed before constructing any amplitudes}

We call the labels inserted directly in the interpolation problem \emph{basic}. At weight $p$ they form a vector space $E_p$. Start with $E_s=\mathbb C W$ and $g_s(W,W)=1$. For $p>s$ call a list $A$ of basic labels \emph{short for $p$} if $w(A)<w_p$. Each entry has weight less than $p$ and cost at least one, so only finitely many weight multisets occur. For example, at $p=s+1$ the only short list with at least two entries is $WW$, since $2<e<3$. Throughout, symmetry means equivariance under simultaneous permutation of positions and labels.

Add a distinguished marking of weight $p$ to a short list $A$ of length at least two. Let $\mathcal F_{p,A}$ consist of sections of $\mathcal L$ multilinear in the basic labels of $A$ and symmetric under permutations of equal weights in $A$. The distinguished marking carries no vector argument yet. Write $R_{p,A}$ for restriction to the thickened boundary $Z$ of \eqref{length}, with the same symmetry on the target. By Lemma~\ref{interpolate} we may fix an equivariant linear right inverse $S_{p,A}$ of $R_{p,A}$. For three points both maps are zero. Put
\begin{equation}\label{free}
 N_{p,A}=\ker R_{p,A},\qquad
 \pi_{p,A}=1-S_{p,A}R_{p,A},\qquad E_p=\bigoplus_A N_{p,A}.
\end{equation}
Thus $N_{p,A}$ consists of the terms left free by the prescribed jets. The projection $\pi_{p,A}$ extracts this freedom by subtracting the chosen lift of the restriction. At three points it is the identity. The sum runs over one list per weight multiset, with zero free part for empty and singleton lists. Since $\mathcal F_{p,A}$ uses only spaces of lower weights, \eqref{free} defines all $E_p$ by induction. Their dimensions are finite and independent of the amplitudes at weight $p$.

A basic label $e\in E_p$ will specify one free term for every short $A$. Evaluating the amplitude on $A$ will then give a linear functional on $E_p$. We include both the labels and these functionals in the primary space $U_p$. We keep the vacuum separate, set $U_p=0$ for $0<p<s$ and take $U_s=E_s$. For $p>s$ the primary space, its physical two-point form and the inverse form in dual bases are
\begin{equation}\label{metric}
 P_p=E_p^*,\quad U_p=P_p\oplus E_p,\quad
 g_p=\begin{pmatrix}K_p&I\\ I&0\end{pmatrix},\quad
 g_p^{-1}=\begin{pmatrix}0&I\\ I&-K_p\end{pmatrix}.
\end{equation}
An insertion from $P_p$ will be called a \emph{projected insertion}. The off-diagonal blocks are the natural pairing of a vector with a functional. The symmetric block $K_p$ pairs two projected insertions and is still unknown. Even if $K_p$ vanishes, every nonzero vector of $P_p$ pairs nontrivially with some basic label. This is the reason for keeping both summands in $U_p$.

We can already choose how to represent each basis vector of $P_p$ on short lists. A functional on $N_{p,A}$ acts on any section of $\mathcal F_{p,A}$ by first applying $\pi_{p,A}$. In a frame with the distinguished point at infinity, label evaluations and Laurent coefficients separate this finite-dimensional space, so a finite linear combination of them implements the functional. Fix such a combination for each basis vector. It is independent of $c$. We will need to show that changing the representative leaves all amplitudes unchanged.

\subsection{The desired identity}

For a cut $A|B$, let $F(A,e)$ denote the function on the $A$ component with a primary label $e$ at the node. We use physical infinity limits on both spheres in the coordinates $X,Y$ of \eqref{cut}. The desired factorization at weight $p$ is
\begin{equation}\label{factor}
 \Pi_p^{A|B} F(A,B)
   =\sum_{\mu,\nu}F(A,e_\mu)(g_p^{-1})_{\mu\nu} F(e_\nu,B).
\end{equation}
Here $e_\mu$ runs through a basis of $U_p$. In geometric normalization one replaces $\Pi_p$ by $\widehat\Pi_p$ and $g_p$ by $b_p$. At $p=0$ the right side is $F(A)F(B)$, with the vacuum insertions forgotten. A missing primary space gives zero.

For a stable split the jet fixes \eqref{factor} only for $p<H_I$. To obtain its Taylor coefficients we include the primary and descendant terms of \eqref{sew} through total weight $H_I-1$. We will have to deduce \eqref{factor} at every higher weight from the amplitudes already constructed.

To insert $v\in P_p$ provisionally, replace its marking by the short lists in its representative. For each list extract $\Pi_p=\epsilon_p\widehat\Pi_p$ by \eqref{strip} in the two infinity frames and apply the specified functional on the list side. To move the surviving insertion to zero use $F(Y,e_\infty)=\epsilon_p I_Y F(1/Y,e_0)$. The two signs cancel in a direct finite-coordinate expansion. Each replacement strictly decreases the cost.

For several projected labels use disjoint clusters. Proposition~\ref{commute} makes the order immaterial for distinct cuts. Two complementary clusters define just one cut, with the singleton rule for the second extraction. We still have to prove that these operations respect all relations among evaluations and give \eqref{metric} in two-point functions.

\paragraph{The choice of the free parts.}
On a basic list with at least three markings, lift the prescribed jets by a fixed equivariant splitting of restriction. There can be at most one marking whose cost exceeds the sum of the others. If it has weight $p$ and label $e\in E_p$, the other markings form a short list $A$ for $p$. In this case use the splitting of \eqref{free} and set
\begin{equation}\label{lift}
 F(e,A)= S_{p,A}(\text{prescribed jets})+\operatorname{pr}_A(e),
\end{equation}
where $\operatorname{pr}_A$ is projection onto the summand $N_{p,A}$. Otherwise we take the free part to be zero, apart from the optional symmetric choice in section~\ref{example}. Lists of length at most two use the previously stated conventions and the basic blocks of \eqref{metric}. In particular two basic labels of weight $p>s$ have vanishing two-point function, as do labels of unequal weights.

Applying $\pi_{p,A}$ to \eqref{lift} recovers $\operatorname{pr}_A(e)$ regardless of the jets. Taking all short lists therefore recovers $e$ itself. We next show why the same finite collection of coordinates suffices on a cut with an arbitrarily long list on the other side.

\section{Simultaneous construction and rank control}\label{rankssec}

\subsection{A single ordering}

There is a potential circularity in \eqref{factor}. For $p>s$, sewing with a primary of weight $p$ uses $g_p^{-1}$, yet the block $K_p$ of $g_p$ can only be read from amplitudes. The way out is to order the calculations by cost. A pair of short lists costs strictly less than $2w_p$, whereas any basic list with a jet prescribing primary exchange at $p$ costs strictly more than $2w_p$. We will determine $K_p$ at the intervening time $2w_p$.

In this section $t$ is a real cost bound, independent of the plumbing parameter of section~\ref{channels}. By time $t$ we carry out the following tasks.

\begin{enumerate}
\item Construct the basic sphere functions of total cost at most $t$.
\item Determine the forms $g_p$ for $2w_p\leq t$. Allow a projected insertion of weight $i$ only after $2w_i\leq t$.
\item Define all functions with allowed projected insertions and total cost at most $t$. Verify \eqref{factor} when the cost of the two lists together, the cost of each of the two lists with its extra node, and twice the node cost are all at most $t$.
\end{enumerate}

For a list $A$ write $d(A)$ for the maximum of $2w_i$ over projected entries, with empty maximum zero. The earliest time at which both sides of \eqref{factor} must be available for a primary of cost $x=w_p$ is
\begin{equation}\label{clock}
 \sigma_p(A|B)=\max\{w(A)+w(B),\,d(A),\,d(B),\,2x,\,x+w(A),\,x+w(B)\}.
\end{equation}
The first term is the cost of the uncut function, the next two allow its projected labels, $2x$ allows the inverse form, and the last two are the costs of the component functions. Take $x=0$ for the vacuum and missing weights below $s$. A basic label in $E_i$ can be used before $2w_i$ because its space was fixed in \eqref{free}. The set of times is locally finite, since a bounded sum permits only finitely many weights and lengths.

Within a single time $t$ the order matters. First construct the basic functions from earlier forms and earlier split identities. Next prove descent, meaning that the coefficient on a short list depends only on its image in $P_p$. This also determines any form due at $t=2w_p$. Then prove \eqref{factor} for all basic splits due at $t$. Finally restore projected insertions and verify the mixed split identities.

\subsection{Extension of the basic functions}\label{extension}

Consider a basic list of total cost $t$. For a stable split $A|B$, each primary contributing to the prescribed jet has $x<\min(w(A),w(B))$ by \eqref{length}. Thus
\[
 2x<t,\qquad x+w(A)<t,\qquad x+w(B)<t .
\]
Both component functions and the inverse form in \eqref{factor} are therefore available at strictly earlier times. For vacuum exchange use the two functions with the nodes forgotten. Sewing by \eqref{sew} gives regular jets by section~\ref{channels}, including the conditions at weights zero and one.

To extend these jets we must check them at each pair of compatible boundaries. Write $a,b$ for the costs of the ends of the three-component sphere and $d$ for the cost of its middle, so $t=a+b+d$. If the primary costs at the two edges are $x,y$, then
\[
 x<\min(a,b+d),\qquad y<\min(b,a+d).
\]
After cutting off the end of cost $a$, we must split the remaining list of cost $b+d+x$ across the second edge. Its factorization at cost $y$ is already known, since
\begin{equation}\label{corner}
 b+d+x<t,\quad b+y<t,\quad x+d+y<t,\quad 2x<t,\quad 2y<t.
\end{equation}
Indeed $b+d+x<t$ follows from $x<a$, and $b+y<t$ from $y<a+d$. The middle component costs $x+d+y<t$ because $x<a$ and $y<b$. The last two inequalities in \eqref{corner} allow both node labels to be projected. Together these bounds cover every term of \eqref{clock}. Interchanging the ends gives the reverse order. In physical frames both orders contract the same three functions against $g_p^{-1}$ and $g_q^{-1}$, where $p,q$ are the two primary weights. A vacuum node deletes a leg. If one leg then remains opposite an end, it transmits only its own primary weight.

The argument never used $y<x+d$. The second primary can lie beyond the jet prescribed on the smaller sphere. The earlier induction step already established the split identity at that weight. Proposition~\ref{commute} now gives agreement on the whole overlap, including descendants at both nodes. Lemma~\ref{interpolate} extends the data. Equation~\eqref{lift} or the fixed choice of free part completes this step. For three points there are no prescribed jets. Equivariant splittings preserve multilinearity and simultaneous permutation symmetry.

\paragraph{A nonzero channel beyond the prescribed orders.}
For $s=9$, the costs at weights $9$ and $10$ are $1$ and $e$. Choose $E\in E_{10}$ with physical coefficient $F(E_\infty,W(1),W(0))=1$ as in section~\ref{example}. The vertical bars in the following list of seven markings indicate the two nodes.
\[
 (W,W)\mid (W,W)\mid (E,W,W).
\]
Propagate the vacuum at the first edge and weight ten at the second. Both contributions lie in the original jets since $0<2$ and $e<\min(2+e,4)$. Now forget the first end. The remaining split is $WW|EWW$, with smaller cost $2<e$, so the prescribed five-point jet stops at weight nine. Yet the weight-ten identity is already available. In \eqref{clock} the larger component with its node costs $(2+e)+e=2+2e$, the verification time for this split. It precedes the seven-point time $6+e$.

The coefficient is nonzero. Taking the vacuum contribution of the last two copies of $W$ leaves the normalized $EWW$ coupling. Appendix~\ref{five} recovers this value directly at $c=26$. Setting unprescribed primary coefficients to zero would therefore spoil agreement at this corner.

A second example checks the inversion sign in Proposition~\ref{commute}. Use end lists $(E,W)$ and $(E,W,W)$, and one middle marking $B\in E_{11}$ at $1$. Since $1+e<e^2$, \eqref{free} allows the coupling of $B,W,E$ to be set to one in the frame $W_0,B(1),E_\infty$. Propagate weights $9,10$ and take the vacuum coefficient of the last two copies of $W$. The right end now transmits $E$ and the left transmits $W$. In this component $I_Z=-1$ cancels $\epsilon_9\epsilon_{10}=-1$ in the inversion of the middle factor. Omitting $I_Z$ would reverse one nonzero coefficient.

\subsection{Short lists and descent to the dual}

Fix $p>s$. By time $2w_p$ we have constructed every basic function with a leg of weight $p$ and a short remainder. To see what the choice of a label at that leg entails, replace it by a formal primary $*$ of weight $p$. A \emph{compatible family} assigns a section $f_A=F(*,A)$ to every short $A$, zero for the empty and singleton lists. On each stable boundary it must satisfy the prescribed sewing conditions, keeping $*$ on its own component.

These are linear conditions on the family. Indeed, let $U\subsetneq A$ be the side away from $*$ and put $M=A\setminus U$. The intermediate cost satisfies $w_q<w(U)$, so the new remainder on the component with $*$ has cost $w_q+w(M)<w(A)$. A projected node label is replaced by its representative, lowering this cost further. A vacuum deletes the node. Thus the restriction of $f_A$ involves only smaller remainders and known functions without $*$.

\begin{lemma}[Free coordinates]\label{freecoords}
At time $2w_p$ and thereafter, $E_p$ maps isomorphically to the space of compatible families by $e\mapsto (F(e,A))_A$. Its inverse is $(f_A)_A\mapsto(\pi_{p,A} f_A)_A$.
\end{lemma}

\begin{proof}
All lists in question cost strictly less than $2w_p$. Their construction makes the family compatible, and \eqref{lift} gives the asserted left inverse. Conversely, subtract from a given family the image of its free coordinates. The difference has zero free parts. Inductively in the remainder cost, its prescribed restriction vanishes because it involves only smaller remainders. The whole section then vanishes by \eqref{free}.
\end{proof}

For fixed labels and positions in $A$, the map $e\mapsto F(e,A)$ is a functional on $E_p$. Denote it by $v_A\in P_p$. Its Laurent coefficients, as $A$ varies, span $P_p$ since together they separate $E_p$.

The issue is whether a relation among these coefficients persists when $A$ is paired across a cut with an arbitrary basic list $R$. We will show that, with $R$ fixed, the resulting coefficients on the short side form a compatible family. By Lemma~\ref{freecoords} this entire family must then come from a single element $D_p(R)$ of $E_p$. This is the descent to the dual space $P_p$.

\begin{lemma}[Descent]\label{descent}
For any basic list $R$, by time $\delta_p(R)=\max(2w_p,w_p+w(R))$ there is a unique $E_p$-valued function $D_p(R)$ such that
\begin{equation}\label{desceq}
 \Pi_p^{A|R} F(A,R)=v_A(D_p(R))\qquad(w(A)<w_p).
\end{equation}
The argument determining $D_p(R)$ uses functions and split identities from strictly earlier times. At the first time $2w_p$, for $w(R)\leq w_p$, these data were constructed without the weight-$p$ inverse form. Later data can depend on the previously fixed $K_p$. Descent requires no new choice of that form.
\end{lemma}

\begin{proof}
Let $t=\delta_p(R)$. The uncut function on the left of \eqref{desceq} is known because $w(A)+w(R)<t$. Fix the labels and positions in $R$ and denote the left side by $Z_A$. By section~\ref{channels} these are regular sections on the $A$ sphere with a new primary leg of weight $p$. An empty or singleton $R$ is covered by unit or singleton propagation. In particular a singleton of weight $p$ gives the family of its own label. Empty and singleton $A$ give zero.

To check compatibility, take a stable boundary on the $A$ sphere separating $U\subsetneq A$ from the new leg and the remaining markings $M=A\setminus U$. Put $x=w_p$, $a=w(A)$, $u=w(U)$, $m=w(M)$ and $r=w(R)$. Since $x>a$, the smaller side costs $u$. Every primary $q$ required in this jet therefore has cost $y=w_q<u$, where $y=0$ for the vacuum or a missing low weight. Now consider the same cluster $U$ in the original uncut function. All labels of $U,M,R$ are basic. By \eqref{clock},
\begin{equation}\label{strictdescent}
 \begin{aligned}
 \sigma_q(U\mid M,R)&=\max\{a+r,2y,y+u,y+m+r\}\\
 &<\max\{2x,x+r\}=\delta_p(R).
 \end{aligned}
\end{equation}
Indeed $y+m+r<a+r<x+r$ and $2y,y+u<2x$. In the original notation these bounds include
\[
 2w_q<2w_p,\quad w_q+w(U)<2w_p,\quad
 w_q+w(M)+w(R)<w_p+w(R).
\]
Thus we can first cut off $U$ from $(M,R)$ using a previously established identity. In particular, no inverse form currently being determined is needed.

Extracting $p$ at the disjoint $R$ end now gives, by \eqref{exchange}, the coefficient
\begin{equation}\label{nested}
 \sum_{\mu,\nu}F(U,e_\mu)(g_q^{-1})_{\mu\nu}
 \Pi_p^{(e_\nu,M)|R}F(e_\nu,M,R).
\end{equation}
For a basic $e_\nu\in E_q$, the last factor is $Z_{(e_\nu,M)}$, with smaller remainder cost $y+m<a$. For $e_\nu\in P_q$ expand its representative on a list $L$ of cost less than $y$. The clusters $L$ and $R$ are disjoint, and the nonempty $M$ separates their cuts. By Proposition~\ref{commute} we may first extract $p$ at $R$ and then apply the projection at $L$ to $Z_{(L,M)}$. Its remainder cost is smaller still. A vacuum deletes the node.

Thus \eqref{nested} gives precisely the primary terms required by compatibility at the formal leg. Lemma~\ref{wardlemma} supplies all their descendants through the prescribed order.

Lemma~\ref{freecoords} gives the unique $D_p(R)$ in \eqref{desceq}. If $w(R)\leq w_p$, every identity used in \eqref{strictdescent} precedes the first use of $g_p^{-1}$. Equality $w(R)=w_p$ can occur only for a singleton, by transcendence of $e$. When $w(R)>w_p$ the same strict inequalities apply, although the earlier functions can now depend on $K_p$.
\end{proof}

\subsection{Closing the induction}

When both lists are short, descent applies at either end of the cut. We can therefore determine $K_p$ at time $2w_p$.

\begin{lemma}[Pairing on the projected space]\label{pairing}
For $p>s$ there is a fixed choice of coefficient tests representing $P_p$, independent of $c$. At time $2w_p$ the physical coefficient on two short lists descends to a unique symmetric form $K_p$ satisfying
\begin{equation}\label{shortshort}
 \Pi_p F(A,R)=K_p(v_A,v_R)
 \qquad(w(A),w(R)<w_p).
\end{equation}
\end{lemma}

\begin{proof}
Let $\mathcal C_p$ be the free span of tests on short lists at weight $p$. A test specifies basic labels and a Laurent coefficient in a component frame. Write $v:\mathcal C_p\to P_p$ for evaluation on the family of Lemma~\ref{freecoords}. For a functional $\ell$ on $N_{p,A}$, extend it to $\mathcal F_{p,A}$ by $\ell\pi_{p,A}$. The coefficient representation of this extension in section~\ref{labels} gives a test $j\ell$. By \eqref{lift} its evaluation on $F(e,A)$ is precisely $\ell(\operatorname{pr}_A(e))$. Choosing tests on a basis and extending linearly yields
\begin{equation}\label{testright}
 j:P_p\longrightarrow\mathcal C_p,\qquad vj=1_{P_p}.
\end{equation}
The test $j\ell$ uses only splittings of finite-dimensional spaces of sections fixed before the amplitudes were constructed. The evaluation map $v$ can depend on $c$, but the same $j$ is a right inverse for every allowed $c$.

Let $H(\alpha,\beta)$ be the physical primary coefficient tested by $\alpha,\beta\in\mathcal C_p$ on the two sides. By \eqref{desceq}, any test $\alpha$ with $v\alpha=0$ annihilates the pairing with every opposite list. Hence $H(\ker v,\mathcal C_p)=0$ and, by symmetry, $H(\mathcal C_p,\ker v)=0$. We may therefore replace $\alpha$ by $jv\alpha$ and likewise for $\beta$, obtaining
\[
 K_p(u,u')=H(ju,ju'),\qquad
 H(\alpha,\beta)=K_p(v\alpha,v\beta).
\]
Surjectivity of $v$ proves uniqueness and independence of the representatives. This proves \eqref{shortshort}. The pairing with a singleton of weight $p$ is natural evaluation by \eqref{lift}. For two complementary representatives of unequal weights the second extraction faces a singleton and vanishes. Thus the two-point form is exactly \eqref{metric}.
\end{proof}

In dual bases, restrict the physical coefficient to the tests given by $j$ and the basic singletons of weight $p$. The matrix of these pairings satisfies
\begin{equation}\label{fixedminor}
 G_{\rm test}=\begin{pmatrix}K_p&I\\ I&0\end{pmatrix},
 \qquad \det G_{\rm test}=(-1)^{\dim E_p}.
\end{equation}
Interchanging the two block columns gives the determinant. This restriction uses fixed linear combinations of rows and columns of the full coefficient matrix. It exhibits $2\dim E_p$ independent directions, even at a central charge where $K_p$ becomes singular.

For example, take $s=9$, $p=10$, and both lists equal to $WW$ at $1,0$. Write $P=v_{WW}$, $P(E)=1$, and $K=K_{10}(P,P)$. Equations \eqref{desceq} and \eqref{shortshort} give
\[
 D_{10}(WW)=K E .
\]
The four-point function of $W$ is constructed at time $4$. We read off $K$ and $D_{10}(WW)$ at time $2e$, before using the inverse form. A shift by $\eta\Delta F$ in \eqref{extra} changes $K$ by $\eta$ and $D_{10}(WW)$ by $\eta E$. When $K=0$, the pair $WW$ still defines a nonzero functional $P$ because $P(E)=1$.

\paragraph{Basic splits.}
Consider a basic split due at the current time. An empty side transmits only the vacuum. A singleton of weight $i$ transmits only the primary branch of weight $i$, and at $p=i$ contraction with the inverse two-point form gives \eqref{factor}. We can therefore assume that both sides have at least two markings. The jet conditions already cover the vacuum and missing weights below $s$.

For $p\geq s$ neither side can have cost exactly $w_p$. If both costs exceed $w_p$, then \eqref{length} places the primary coefficient inside the prescribed jet. This covers $p=s$. Otherwise one side, say $A$, is short for $p$. In that case $w(A)+w(B)<w_p+w(B)$ and $w_p+w(A)<2w_p$, so $\sigma_p(A|B)=\delta_p(B)$. We can apply descent at the very time it is needed.

To evaluate the right side of \eqref{factor}, order the node labels as $P_p,E_p$ in dual bases. The short-side covector and its contraction are
\begin{equation}\label{cancel}
 F(A,\cdot)=(v_A^{\mathsf T}K_p,v_A^{\mathsf T}),\qquad
 F(A,\cdot)g_p^{-1}=(v_A^{\mathsf T},0).
\end{equation}
The first slot follows from \eqref{shortshort}, and the second is evaluation. In the product the two terms containing $K_p$ cancel. Thus only the $P_p$ entries on the opposite component survive.

For $\xi\in P_p$, applying the fixed test $j\xi$ to \eqref{desceq} gives $F(\xi,B)=\xi(D_p(B))$ by \eqref{testright}. Hence those surviving entries are exactly the coordinates of $D_p(B)$. The contraction gives $v_A(D_p(B))$, as required by \eqref{desceq}. We have used only one projected insertion against a basic list, so this step is independent of the argument for several such insertions below.

\begin{lemma}[Several projected insertions]\label{mixed}
At the current time, the mixed functions are independent of the representatives of all projected legs. They satisfy \eqref{factor} for each split due at this time.
\end{lemma}

\begin{proof}
To project a leg of weight $i$ we extract its physical primary coefficient on the representative cluster, apply the chosen test and restore the original coordinate as in section~\ref{labels}. Expand every projected leg of a mixed list of cost $T_0\leq t$ into its basic representatives. First project one leg of weight $i$ while keeping the other expansions as a combined basic list $R$. Since every expansion lowers the cost,
\begin{equation}\label{projtime}
 \delta_i(R)=\max\{2w_i,w_i+w(R)\}
       \leq\max\{2w_i,T_0\}\leq t .
\end{equation}
Thus Lemma~\ref{descent} already applies. A change of representative in the kernel of evaluation gives zero before we project any other leg. All subsequent projections are linear, so the difference remains zero. Proposition~\ref{commute} allows us to start with any of the distinct cuts. Replacing one representative at a time proves independence for the whole list, with the complementary case understood as below.

For a stable mixed split, replacing projected legs cannot increase either side cost and removes their double costs from \eqref{clock}. Apply the basic split identity proved through time $t$. Each external cluster and the central cut give distinct compatible edges, since each original side has at least two legs. Proposition~\ref{commute} moves each external projection past the central extraction.

If a node label is itself projected, expand its fixed representative on that component before applying the external projections. The component costs with the new node, and every double cost, are bounded by \eqref{clock}. This uses only basic split identities and descent.

For a vacuum node, forget its marking. A component reduced to one projected leg and one basic leg gives natural evaluation at equal weights and zero otherwise. For two projected legs the representative clusters are complementary, so they define a single cut. At equal weights its value is one copy of $K_i$ by \eqref{shortshort}. At unequal weights the second extraction faces a singleton and vanishes. The same argument applies to a mixed list of length two. A singleton side of the original split is handled directly by the two-point form. This exhausts the unstable cases.
\end{proof}

This completes all tasks at time $t$. The induction starts with the empty function, the singleton rules and the normalized two-point function of $W$. For any fixed $p$ every finite pair of lists eventually reaches its verification time. Although these times grow with the lengths of the lists, the space $U_p$ in \eqref{factor} stays fixed. Hence we can combine all lengths into one matrix.

\begin{corollary}[Exact channel ranks]\label{ranks}
Let $r_p$ be the rank of the geometric primary coefficient matrix in which both indices run over all Laurent coefficients of basic lists at weight $p$. Then
\[
 r_0=1,\qquad r_p=0\ (0<p<s),\qquad r_s=1,\qquad
 r_p=2\dim E_p\ (p>s).
\]
\end{corollary}

\begin{proof}
Every finite submatrix factors through $U_p$ by \eqref{factor}, so its rank is at most $\dim U_p$. For $p>s$ the fixed tests in \eqref{fixedminor} attain this bound, since they involve only finitely many rows and columns. At $p=s$ use the normalized singleton $W$, and at $p=0$ use the empty list. Passage to geometric normalization multiplies the matrix by $(-1)^p$ and preserves its rank.
\end{proof}

\section{Reconstruction from the joint channel ranks}\label{recon}

A cut of a sphere gives a pairing between two lists of insertions. We will turn the rank of that pairing, after removing descendants, into the number of independent primary states. The main point is to show that the same space of states carries all the field modes. We give a reconstruction argument in the spirit of refs.~\cite{GG,RoitmanG}, separating the hypotheses on the sphere functions from their construction.

\begin{proposition}[Reconstruction from sphere functions]\label{reconstruction}
Suppose that the basic primary functions for all finite lists are rational, projectively covariant and symmetric under simultaneous permutations of points and labels. Assume the collision and regularity conditions of section~\ref{channels}, the stated empty, one- and two-point rules, vacuum deletion and, at every cut, unit propagation and vanishing first level. Use a common central charge in the Ward identities and suppose that all required Gram matrices, with the vacuum quotient understood, are invertible. If every geometric primary coefficient in \eqref{strip} has finite joint rank $r_p$, then the functions reconstruct a simple VOA of CFT type with primary multiplicities $r_p$ and a nondegenerate invariant bilinear form.
\end{proposition}

We prove Proposition~\ref{reconstruction} in the rest of this section. Fix $p$ and use the primary tensor $H_p$ of \eqref{strip}. An index of its matrix specifies a list of basic labels and one ordered Laurent coefficient on that side of the cut. The matrix includes all list lengths at once. Bounds for separate lengths could grow without limit, whereas Corollary~\ref{ranks} gives a single finite rank $r_p$ for our family.

First recover the primary space $U_p$. Quotient the free span of the indices by the radical of this symmetric matrix. The quotient has dimension $r_p$ and carries a nondegenerate form $b_p$. Choose indices whose classes $e_\mu$ form a basis. Extracting the corresponding coefficients on one side leaves rational functions $\lambda_X(e_\mu)$ of the points on the other side. Contracting these columns with the inverse form recovers every matrix entry. With both nodes at infinity this gives
\begin{equation}\label{geomrank}
 H_p(X,Y)=\sum_{\mu,\nu}\lambda_X(e_\mu)(b_p^{-1})_{\mu\nu}\lambda_Y(e_\nu).
\end{equation}
The identity holds as a rational function because it holds on all ordered Laurent coefficients. For the explicit spaces $U_p$ of section~\ref{labels} we can read the columns directly from \eqref{factor}. In the notation of \eqref{move}, with $|p\rangle$ the highest vector of $M_p$, take
\[
 \lambda_X(e;|p\rangle)=\epsilon_p F(X,e_\infty),\qquad b_p=\epsilon_p g_p .
\]
The two column signs cancel in \eqref{geomrank}. The sign of $b_p^{-1}$ then converts the physical coefficient to $H_p$. Equation~\eqref{move} keeps the same column sign for every descendant. Unit propagation gives $U_0=\mathbb C$ and $b_0=1$, while the vanishing first level gives $U_1=0$.

\subsection{An explicit map onto a Virasoro module}

We next restore the descendants of each primary. Assign weight $p+k$ to level $k$ of the branch with highest weight $p$, and make summands with distinct pairs $(p,k)$ orthogonal. The candidate state space and its form are
\begin{equation}\label{target}
 \mathcal H=\bigoplus_{p\geq0}U_p\otimes M_p,\qquad
 B|_{p,k}=b_p\otimes G_{p,k}.
\end{equation}
So far only Virasoro acts on $\mathcal H$. At weight $m$ only the branches with $0\leq p\leq m$ contribute, so the weight space is finite dimensional with a nondegenerate form.

To construct the other actions, start with formal mode words $u$ in the basic fields and the stress tensor acting on the empty word $\mathbf 1$. Write $A(z)=\sum_i A_i z^{-i-h_A}$ and give $A_i$ degree $-i$. The degree $\deg u$ is the sum of these degrees. For the corresponding list $X$, let $[u]$ extract the specified Laurent coefficient in radial order, with the leftmost mode at the outermost point.

Extend the column functions to node descendants by \eqref{move} and to stress-tensor insertions by \eqref{polynomial}. We define a linear map $\rho$ from words to $\mathcal H$ by prescribing all pairings of its image. For $v\in M_p$ set
\begin{equation}\label{rhodef}
 B(\rho u,e_\mu\otimes v)=[u]\lambda_X(e_\mu;v).
\end{equation}
Homogeneity makes the right hand side vanish unless $\deg u$ equals the weight of $e_\mu\otimes v$. Thus \eqref{rhodef} specifies a unique vector in a single weight space, zero for negative degree.

For example, a singleton of weight $p$ represents its class in the quotient defining $U_p$. In our family the singleton rule gives only the primary top at degree $p$, with $b_p(\rho(A_{-p}\mathbf 1),e)=\epsilon_p g_p(A,e)$. Since $b_p=\epsilon_p g_p$, we have $\rho(A_{-p}\mathbf 1)=A\otimes|p\rangle$ even for odd $p$, in particular for $W$ at $s=9$.

The map already respects Virasoro modes. Insert $T(y)$ outside $X$ and extract $y^{-i-2}$ from \eqref{polynomial}. For $i\leq-2$ the polynomial part gives $\lambda_X(e_\mu;L_{-i}v)$. For $i\geq-1$ the expansion of the polar part at infinity gives the same expression by \eqref{move}. Contravariance of $G_{p,k}$ therefore implies
\begin{equation}\label{intertwine}
 \rho(L_i u)=L_i\rho(u).
\end{equation}

To prove surjectivity, start with the empty word, which gives the vacuum. Suppose all weights below $m$ are in the image. Equation~\eqref{intertwine} supplies every weight-$m$ descendant of a lower branch. The projections of words made solely of basic fields onto $U_m\otimes|m\rangle$ span this space by the definition of joint rank. For our family one may use just the tests in \eqref{fixedminor} for $m>s$. Subtracting the descendants already available then gives the whole primary space at $m$. This argument allows arbitrary integer mode indices.

\subsection{The form and the mode action}

For a generating mode $a$ to act by $\rho u\mapsto\rho(au)$, it must preserve the relations among words. We identify these relations by computing $B$ directly from the original functions. Let $\phi$ extract the prescribed vacuum coefficient of a word, including the Ward extensions. Define a linear anti-involution on mode words by
\[
 A_i^\vee=(-1)^{h_A}A_{-i},\qquad (uv)^\vee=v^\vee u^\vee .
\]
In particular $L_i^\vee=L_{-i}$. Inversion reverses radial order and gives $\phi(w^\vee)=\phi(w)$. We claim that
\begin{equation}\label{bilinear}
 \phi(u^\vee v)=B(\rho u,\rho v).
\end{equation}
First take words made solely of basic fields, $u$ on the $Y$ side and $v$ on the $X$ side of \eqref{cut}. Expand with $|y_1|>\cdots>|y_a|$, $|x_1|>\cdots>|x_b|$ and $|t x_i y_j|<1$ for all $i,j$. The outer positions $1/y_j$ appear in reverse radial order. The Jacobian for a letter of weight $h$ changes the mode index and supplies its sign, since
\[
 (-y^{-2})^h(1/y)^{-i-h}=(-1)^h y^{i-h}.
\]
Thus $[u]_Y[v]_X$ applied to $C(t;X,Y)$ gives $t^{\deg v}\phi(u^\vee v)$. On the sewn side of \eqref{strip}, separate homogeneity requires $\deg u=\deg v=p+k\geq0$. At this degree \eqref{geomrank} and \eqref{sew} contract the two sets of coefficients with $b_p^{-1}\otimes G_{p,k}^{-1}$. By \eqref{rhodef} the sum is exactly the right hand side of \eqref{bilinear}, times the same power of $t$.

This comparison uses only finitely many branches and levels at any fixed degree. The cross factors $(1-tx_i y_j)^{-N}$ expand in nonnegative powers of $t$. Lemma~\ref{wardlemma} extends the calculation to words containing stress tensors, even on an otherwise empty side.

Since $\rho$ is onto and $B$ is nondegenerate, the radical of the pairing on words is precisely $\ker\rho$. If $v\in\ker\rho$ and $a$ is a generating mode, then $\phi(u^\vee av)=\phi((a^\vee u)^\vee v)=0$ for every $u$. Hence $av\in\ker\rho$ as required. All generating modes act on the quotient $\mathcal H$, with the original Virasoro action by \eqref{intertwine}.

\subsection{Local fields, simplicity and the invariant form}

The grading ensures that sufficiently positive modes annihilate each state. For any test word the vacuum matrix element with an innermost insertion $A(z)$ is regular at $z=0$, since the origin carries no other marking. By \eqref{bilinear} and nondegeneracy this gives $A(z)\mathbf 1\in\mathcal H[[z]]$. Taking contour differences of the Ward identities between arbitrary test words gives the Virasoro bracket and
\[
 [L_i,A_j]=((h_A-1)i-j)A_{i+j}
\]
for each basic primary. In particular $[L_{-1},A(z)]=\partial_z A(z)$, $L_{-1}$ kills the vacuum and $L_0$ acts by degree.

Locality requires a pole bound for each pair of fields that works against \emph{every} pair of test words. For adjacent basic insertions $A(z),B(w)$ put $z=w+r$. On a stable split the normalized function $r^{h_A+h_B}F$ is regular at $r=0$ because the propagated weight is nonnegative. The two- and three-point formulas give the same bound on unstable splits. An exterior stress tensor acts by a vector field regular on the collision disc. By \eqref{regular} it preserves the bound, including the deletion terms. This remains true for any number of exterior stress tensors. If $T$ is itself in the colliding pair, the Ward principal parts have order at most two against a primary and four against another $T$.

Multiplication by $(z-w)^{h_A+h_B}$ therefore removes the diagonal pole. With the other points held in the same radial order, the expansions for $|z|>|w|$ and $|w|>|z|$ now agree. The exponent is independent of all other insertions, so we can extract their mode coefficients with the same exponent. Since words span and the form is nondegenerate, this proves
\begin{equation}\label{uniflocal}
 (z-w)^{h_A+h_B}[A(z),B(w)]=0
\end{equation}
on the whole space.

The fields are local and translation covariant, and their integer mode words span $\mathcal H$. The reconstruction theorem now gives the state--field correspondence with conformal vector $L_{-2}\mathbf 1$ (see ref.~\cite{Kac} and theorems 1.1 and 3.1 of ref.~\cite{KacExt}). Here it matters that the modes may have either sign. To see why, close the generating fields and the identity under all integer products. Dong's lemma preserves locality, and the residue formula preserves translation covariance. The constant term of the $n$th product acting on the vacuum is $A_{(n)}B(0)\mathbf 1$, where $A_{(n)}=A_{n+1-h_A}$ in our mode convention. Thus evaluation on the vacuum at zero is onto.

For injectivity, suppose the constant term of $a(z)\mathbf 1$ vanishes. Translation gives $a(z)\mathbf 1=0$ as a series. If $a(z)v=0$ for a shorter word $v$, locality implies $(z-w)^N a(z)A(w)v=0$ for some $N$. The product belongs to $\mathcal H((z))((w))$, where $z-w$ is invertible. Cancelling the factor shows that $a(z)$ kills every $A_i v$. Induction on word length gives $a(z)=0$. Inverse evaluation assigns a field to every state, without assuming strong generation.

Write $V$ for the resulting VOA. Invariant bilinear forms correspond to functionals on $V_0/L_1V_1$ \cite{LiForm,RoitmanB}. Here $V_0=\mathbb C\mathbf 1$ and $V_1=0$, so there is a unique such form normalized on the vacuum. Its adjoint on the basic primaries and the quasi-primary $T$ is $\vee$. Moving the modes of the first word across the pairing then identifies this form with $B$ by \eqref{bilinear}.

Nondegeneracy now proves simplicity. Any nonzero ideal contains a nonzero homogeneous vector $v$ by $L_0$ stability. Choose a word $u$ of the same degree with $B(\rho u,v)\ne0$. Then $u^\vee v$ has weight zero and nonzero vacuum coefficient. The ideal contains the vacuum and hence all of $V$.

Finally, the vacuum branch omits partitions containing a part one, while each positive-weight branch has a full Verma basis. Writing $d(k)$ for the partition number, zero for $k<0$, gives
\begin{equation}\label{dims}
 \dim V_m=d(m)-d(m-1)+\sum_{p=2}^m r_p\,d(m-p).
\end{equation}
Invertibility of the Gram matrices excludes additional singular vectors. Thus $r_p$ counts precisely the primary states at weight $p$, completing the proof of Proposition~\ref{reconstruction}. Corollary~\ref{ranks} and the singleton normalization now give the first primary in Theorem~\ref{main}.

\section{Dependence on the central charge}\label{parameter}

A rank calculation over $\mathbb C(c)$ determines the dimension at generic $c$. To specialize the \emph{same} graded basis at every $c\in\mathbb C\setminus(-\infty,1]$, we must also control all divisions in sewing and reconstruction. We first locate the zeros of the Virasoro Gram determinants, then exhibit representatives of the basis vectors that involve only these denominators.

In the Kac determinant formula reviewed in ref.~\cite{KR}, write $c=13-6(z+z^{-1})$ with $z\ne0$. For a positive integer highest weight $h$, a zero requires
\begin{equation}\label{kac}
 (r^2-1)z^2-2(ru-1+2h)z+(u^2-1)=0,\qquad r,u\geq1 .
\end{equation}
In the quadratic case one quarter of the discriminant is $(r-u)^2+4h(ru-1)+4h^2$. Thus the roots are real, and the signs of the coefficients force every nonzero root to be positive. The linear cases give the same conclusion. Hence $z+z^{-1}\geq2$ and $c\leq1$. At $h=0$ this argument still applies except for $(r,u)=(1,1)$, which gives a zero for every $c$. We must remove precisely this contribution on passing to the vacuum quotient.

For this purpose let $h$ vary near zero at fixed $c$. In the level-$k$ basis of ordered monomials, $k\geq1$, put the words ending in $L_{-1}$ last. They span the descendants of $L_{-1}|h\rangle$ at this level. Write $G^{\rm vac}_{0,k}$ for the vacuum quotient form in the remaining basis. We claim that
\begin{equation}\label{vaclimit}
 G_{h,k}=
 \begin{pmatrix}
 G^{\rm vac}_{0,k}+O(h)&O(h)\\
 O(h)&2hG_{1,k-1}+O(h^2)
 \end{pmatrix}.
\end{equation}
Indeed $L_{-1}|h\rangle$ has self-pairing $2h$ and weight $1+h$. At $h=0$ its descendants lie in the radical, giving the off-diagonal estimates. For the last block, normal order the modes between two copies of this vector. The terms treating it as a highest vector give $2hG_{1+h,k-1}$. Of the positive modes only $L_1$ can act nontrivially on it, giving $2h|h\rangle$. Pairing the resulting word with a vector of the last block supplies a second factor of $h$. Replacing $G_{1+h,k-1}$ by $G_{1,k-1}$ in the leading term also costs only $O(h^2)$ in \eqref{vaclimit}.

Divide each of the last $d(k-1)$ rows by $2h$ and take the limit at $h=0$. The resulting matrix is block lower triangular, so
\[
 \lim_{h\to0}\frac{\det G_{h,k}}{(2h)^{d(k-1)}}
 =\det G^{\rm vac}_{0,k}\,\det G_{1,k-1}.
\]
No inverse of the vacuum block was used. For $c\notin(-\infty,1]$ the Kac determinant has a zero of order exactly $d(k-1)$ at $h=0$, all from the universal factor. The limit is therefore nonzero, proving invertibility on the quotient.

For the vacuum quotient one can also read off the required nondegeneracy from the vacuum determinant of Gorelik and Kac (theorem 4.2.1 of ref.~\cite{GK}). Its possible zeros are at $c=1-6(p-q)^2/(pq)$ with coprime integers $p>q>1$. The block argument above keeps track of the basis used in our reconstruction.

Let $\mathcal R$ be the subring of $\mathbb C(c)$ obtained from $\mathbb C[c]$ by adjoining the reciprocals of these Gram determinants, using the quotient at weight zero. At any fixed list and level, sewing and primary extraction involve only finitely many such inverses. The splittings and coordinate functionals in \eqref{free} are independent of $c$, and \eqref{testright} uses fixed tests for the same primary coordinates. In particular the entries of $K_p$ are obtained by evaluation on these tests. The inverse in \eqref{metric} is polynomial in $K_p$, so a drop in the rank of $K_p$ introduces no new denominator. Induction in the order of section~\ref{rankssec} thus keeps the coefficients in $\mathcal R$.

It remains to represent the common basis by mode words over $\mathcal R$. For $p>s$ and a short list $A$, the covector $F(A,\cdot)$ determines the weight-$p$ primary component by \eqref{rhodef}. Raising the node index in the $P_p,E_p$ order gives
\begin{equation}\label{toplift}
 b_p^{-1}\epsilon_p F(A,\cdot)^{\mathsf T}
 =g_p^{-1}F(A,\cdot)^{\mathsf T}
 =\begin{pmatrix} v_A\\0\end{pmatrix}.
\end{equation}
The last equality is the transpose of \eqref{cancel}. Applying the coefficient tests $j$ of \eqref{testright} thus gives fixed words or linear combinations of words with any prescribed basis vector of $P_p$ as primary component. Singletons do the same for $E_p$ and $W$, and the empty word represents the vacuum.

Proceed by induction on total weight $m$. Descendants of lower branches already have representatives by \eqref{intertwine}. For a primary at weight $m$, start with the representative just constructed and compute its components in the lower branches using $b_p^{-1}\otimes G_{p,k}^{-1}$ in \eqref{rhodef}, with $p+k=m$. Subtracting their representatives isolates the desired primary using only coefficients in $\mathcal R$.

Applying a generating mode to such a representative and using \eqref{rhodef} gives matrix entries in $\mathcal R$. The integer product formula extends this to the fields of arbitrary states, since truncation makes each coefficient acting on a fixed vector a finite sum. Every mode coefficient in the common graded basis is therefore rational in $c$ and regular throughout $\mathbb C\setminus(-\infty,1]$. This controls each coefficient separately and makes no claim that the union of their pole sets is finite.

\section{A spin-nine current and the growth of the spectrum}\label{example}

\subsection{A weight-ten pair invisible in a four-point coefficient}

The first two weights of the extension already illustrate why the rank must be measured using different external fields. Take $s=9$. Write $W$ for the new primary and abbreviate a list of two copies of it by $WW$. Their combined cost is $2$, while $w_{10}=e$. Since $2<e<3$, $WW$ is the only short list of length at least two for weight ten. At three points there are no boundary conditions, and a field of even weight ten can couple to two identical bosonic fields of weight nine. This gives one free coordinate, so $\dim E_{10}=1$ and $r_{10}=2$. In particular
\[
 \dim V_9=8+1=9,\qquad \dim V_{10}=12+1+2=15 .
\]
The vacuum module contributes eight and twelve states, respectively, by counting partitions without parts one. At weight ten the other three states are $L_{-1}W$ and two new primaries.

Choose a basic field $E\in E_{10}$ with physical three-point coefficient $F(E_\infty,W(1),W(0))=1$. Denote by $P\in P_{10}$ the primary projection of $WW$ at weight ten. Define $K=g_{10}(P,P)$. The same projection pairs to one with $E$. In the ordered basis $P,E$, \eqref{metric} becomes
\[
 g_{10}=\begin{pmatrix}K&1\\1&0\end{pmatrix},\qquad F(WW,\cdot)=(K,1).
\]

Sewing two copies of $WW$ contracts the row $(K,1)$ with its transpose through $g_{10}^{-1}$. The result is $K$. Thus at $K=0$ the identical four-point function loses the entire weight-ten primary contribution even though $P$ has a nonzero pairing with $E$. Indeed $\det g_{10}=-1$ for every $K$. This cancellation is independent of basis. For instance, when $K=0$ the vectors $(P+E)/\sqrt2$ and $i(P-E)/\sqrt2$ are orthonormal for the complex bilinear form. Their couplings to $WW$ are $1/\sqrt2$ and $-i/\sqrt2$. The squares sum to zero. A sum of absolute squares, as in a positive Hermitian norm, would give one.

\paragraph{Choosing the four-point coefficient.}
We now realize $K=0$ within the construction. In the frame $\infty,1,z,0$ put $x=z(1-z)$ and add a multiple of
\begin{equation}\label{extra}
 \Delta F(z)=x^{-8}(1-x)^3
\end{equation}
to the four-point function of $W$. This function is invariant under $z\mapsto1-z$, obeys $\Delta F(1/z)=z^{18}\Delta F(z)$ and has no poles away from collisions. For each of the three splits the smaller cost is $2$, so $H_I=\lceil9+\log 2\rceil=10$. The normalized expansion $z^{18}\Delta F(z)$ starts at order ten with coefficient one. All lower coefficients are unchanged. Crossing gives the same statement in the other channels. The addition therefore shifts $K$ by precisely the chosen multiple and preserves every prescribed jet. We make this choice at the four-point step, before using the amplitude elsewhere. The required multiple belongs to the coefficient ring of section~\ref{parameter}.

To see the cancellation explicitly at $c=26$, write a crossing-symmetric four-point function as
\begin{equation}\label{fourpoint}
 F(z)=x^{-18}\sum_{j=0}^6 a_j x^{2j}(1-x)^{18-3j}.
\end{equation}
Each summand obeys the same two crossing relations as \eqref{extra}. At $c=26$ one choice with $K=0$ is
\[
 (a_0,a_1,a_2,a_3)=\left(1,-\frac{153}{13},\frac{765}{19},-\frac{7089}{190}\right),
\]
\[
 (a_4,a_5,a_6)=\left(\frac{46359}{391685},\frac{10180773}{14492345},0\right).
\]
Here is how to check the cancellation. Through level eleven we want the normalized four-point coefficients to agree with those of the vacuum block. The spin-nine branch is absent because exchanging two identical copies of $W$ changes the sign of the three-point tensor $WWW$. The same argument excludes an odd primary of spin eleven. Thus through level eleven only the weight-ten family can be added to the vacuum block.

For a vacuum partition $I=(i_1,\ldots,i_k)$ at level $n$, with every $i_a\geq2$, set
\[
 d_I=\prod_{a=1}^k\left(9(i_a-1)+\sum_{b>a}i_b\right),\qquad
 b_n=d^{\mathsf T}G_{0,n}^{-1}d .
\]
Take $b_0=1$ and $b_1=0$. The entries $d_I$ are the descendant couplings obtained from \eqref{move} at $1,0$. Contracting them with the inverse vacuum Gram matrix gives the vacuum block coefficient $b_n$. For example $b_2=162/c$ and $b_4=(729c+71766)/(c(5c+22))$. To compare with the full function, let $B_{jn}$ be the coefficient of $z^n$ in the $j$th term of \eqref{fourpoint} after multiplication by $z^{18}$ and omission of $a_j$. Binomial expansion gives
\[
 B_{jn}=\sum_{k=0}^{\min(18-3j,n-2j)}
 (-1)^k\binom{18-3j}{k}\binom{n+17-4j-2k}{n-2j-k}.
\]
Since $B_{jn}=0$ for $n<2j$ and $B_{j,2j}=1$, the equations at even levels $0,2,\ldots,10$ determine $a_0,\ldots,a_5$ successively. The last equation sets $K=0$. The parameter $a_6$ enters only at level twelve and has been set to zero in the example. Substitution also checks every intervening odd level, giving $\sum_j a_j B_{jn}=b_n$ for all $0\leq n\leq11$.

The vanishing at level ten concerns the primary contribution \emph{after} removal of the vacuum descendants. Deleting $P$ would change the mixed correlators, as the calculation in Appendix~\ref{five} shows. This particular choice $K=0$ also excludes a positive unitary real form preserving the conformal vector. Such a real structure would fix the unique weight-nine primary up to phase and hence also its even-weight self-product projection up to phase. A nonzero vector of this kind cannot have zero invariant self-pairing in a unitary theory.

This distinction matters when comparing with the bootstrap bounds of ref.~\cite{AGL}. Result~3.2 there assumes strong generation by $T$ and $W$ alone. Here the $WW$ OPE contains the independent primary $P$ of spin ten even at $K=0$. This extra even spin lies below $2s=18$, also outside the hypothesis of result~5.2 of that work.

\subsection{Growth for every first weight}

Return to arbitrary $s\geq9$. The proof of finite joint rank controls each fixed weight separately. To see how rapidly the ranks grow with the weight, it suffices to keep only three-point data.

Let $m_p=\dim E_p$, with $m_s=1$. For $s\leq i<j<p$, the ratio $(w_i+w_j)/w_p$ is at most $e^{-2}+e^{-1}<1$. Thus every pair of basic fields at distinct weights $i,j$ forms a short list for $p$. At three points there is no boundary, and distinct weights impose no exchange constraint. Such a pair contributes $m_i m_j$ independent coordinates to \eqref{free}. Summing gives
\begin{equation}\label{growth}
 m_p\geq\sum_{s\leq i<j<p}m_i m_j .
\end{equation}
Let $a$ be the smallest even integer strictly above $s$. The $WW$ coordinate gives $m_a\geq1$. If $s$ is even the intervening odd weight $s+1$ need not contribute. The pair $(s,a)$ gives $m_{a+1}\geq1$, and the three pairs from $s,a,a+1$ give $m_{a+2}\geq3$.

Now keep just $(p-2,p-1)$ in \eqref{growth}. For $p\geq a+3$ this yields $\log m_p\geq\log m_{p-1}+\log m_{p-2}$. Starting with $\log m_{a+2}\geq\log 3$, the logarithms grow at least as fast as a positive multiple of the Fibonacci sequence. In particular $(\log m_p)/p$ tends to infinity. Since $\dim V_p\geq m_p$, the root test gives $\limsup_p(\dim V_p)^{1/p}=\infty$. This proves the zero-radius assertion of Theorem~\ref{main}.

\paragraph{Comparison with the spin count.}
The same construction also explains why the single-correlator bound of ref.~\cite{AGL} is consistent with our examples. Write $n_e(s,2s-2)$ for the number of \emph{distinct even spins} of strong generators in this inclusive range, as in eq.~(2.37) there. Multiple independent generators of the same spin count only once.

Every even $p$ with $s<p<2s$ admits the short list $WW$, since $2<\exp(p-s)$. Its three-point coordinate is allowed by Bose symmetry, so $E_p$ is nonzero. The corresponding new primary requires a strong generator at that spin. Indeed, below $2s$ a normal product contains at most one factor from outside the Virasoro vacuum module. Multiplication by $T$ and its derivatives then produces only states in Virasoro families of lower weights, which have no further singular vectors at the charges considered here. Including $W$ itself when $s$ is even gives
\[
 n_e(s,2s-2)=\left\lfloor\frac{s}{2}\right\rfloor
 >\left\lfloor\frac{s-1}{3}\right\rfloor \qquad (s\geq9).
\]
Result~5.4, eq.~(5.7), of ref.~\cite{AGL} gives a sufficient condition for exceptionality with the inequality reversed. At $s=9$, for example, there are four spins $10,12,14,16$ while the right-hand floor is two. Evading that test leaves the existence problem open. The factorization proof supplies the required amplitudes at every weight.

\paragraph{Why a finite strong generating set cannot suffice.}
Suppose that finitely many fields of positive weights $h_i$ strongly generate $V$. Counting each of their derivatives as a letter gives the series $L(q)=\sum_i q^{h_i}/(1-q)$. Every iterated normal product is a bracketed word. Even allowing all orders and at most $4^k$ bracketings of a word of length $k$ gives an upper bound $\sum_{k\geq0}(4L(q))^k$ on the state count for real $q>0$ sufficiently small. This series converges when $4L(q)<1$, contradicting the zero radius just proved.

\section{Discussion}\label{discuss}

No finite inspection of the low-spin spectrum can establish Virasoro symmetry alone under the hypotheses of Theorem~\ref{main}. Even with $c>1$ fixed, the spectrum through any chosen weight can coincide with the Virasoro vacuum spectrum while an extra current first appears higher up. Varying $c$ over an open interval preserves the chosen gap.

Two features of the construction explain how this is possible. First, a finite jet at a collision constrains only the beginning of an OPE. Higher coefficients can be required by a different degeneration, as the seven-point example in section~\ref{extension} illustrates. The short lists control these coefficients for any number of external fields. Second, the basic subspace $E_p$ is totally isotropic for $p>s$, meaning that all pairings within it vanish. Pairing it with $P_p$ keeps the full form nondegenerate and permits \eqref{cancel} even for singular $K_p$. The spin-nine example makes the distinction visible in a mixed five-point function.

What changes on the torus? In higher-spin CFTs, vacuum state counts and modular invariance can constrain the allowed symmetry \cite{CLM,AJ}. Here an obstruction already appears before any modular transformation. The vacuum character would sum the contributions of all states,
\[
 \chi_V(q)=q^{-c/24}\sum_{m\geq0}(\dim V_m)q^m .
\]
By \eqref{growth} the series diverges for every real $0<q<1$. In a compact unitary CFT the vacuum sector contributes with positive multiplicities to a finite thermal trace. Thus none of these algebras can occur as its chiral algebra. This argument applies to every family constructed here, independently of the special choice $K=0$ in section~\ref{example}.

The growth also rules out $C_2$-cofiniteness. In vertex mode notation, Zhu's condition \cite{Zhu} requires the quotient by the span of the states $a_{(-2)}b$ to be finite dimensional. Under this condition the vacuum character converges for $0<|q|<1$ by proposition~10 of ref.~\cite{GN}. Equivalently, lifts of a finite homogeneous basis of this quotient would strongly generate $V$ by theorem~4.11 of ref.~\cite{LiFil}. In particular, sewing theorems that require $C_2$-cofiniteness cannot be used to construct these examples.

The open question closest to our construction is whether a positive radius of convergence alone bounds the first primary spin. This growth condition follows from finite strong generation, as shown above, and makes sense without a unitary structure. A way to test its role would be to reduce the free three-point data responsible for \eqref{growth} while preserving the factorization identities of section~\ref{rankssec}. The spin-eight question for compact unitary CFTs remains open.

\section*{Acknowledgments}
Z.Y. is supported by
 funds from the UCAS program of Special Research Assistant, and partly supported by NSFC Grant
No. 12175237.

\section*{Use of AI tools}
OpenAI's ChatGPT and Codex were used in developing and checking the arguments, preparing and testing the verification programs, and drafting and revising this manuscript.

\appendix
\section{An independent five-point check}\label{five}

The seven-point configuration of section~\ref{extension} uses a weight-ten channel on a smaller sphere. For the five-point split $WW|EWW$ the prescribed jet ends at weight nine. Can we recover the next coefficient without using the rank theorem? At $s=9$ and $c=26$ we will solve for the five-point function using only the lower-point input, covariance, permutation symmetry, pole bounds and Ward identities. We then extract the weight-ten coefficient from the solution.

The test is especially informative at $K=0$. A successful reconstruction must give a nonzero pairing with $E$ even though the identical four-point function has no weight-ten primary exchange. We keep $K$ variable to separate the part fixed by this pairing from the part that remembers the four-point data.

\subsection{Lower-point data and the polynomial space}

We use $F(E_\infty,W(1),W(0))=1$. In this appendix $w,x$ are positions, and the product variable denoted by $x$ in \eqref{fourpoint} becomes $x(1-x)$. Write $F_4(x)$ for that four-point function evaluated at $z=x$. Increase the displayed coefficient $a_5$ by $K$ and allow arbitrary $a_6$. It is convenient to clear its two finite poles by defining
\[
 A(x)=x^{18}(x-1)^{18}F_4(x).
\]
The vacuum calculation of section~\ref{example} gives $[x^n]x^{18}F_4-b_n=0$ for $0\leq n\leq9$. At levels ten and eleven the differences are $K,5K$, the first two coefficients of $K x^{18}\Delta F$. They correspond to the primary and its first translation descendant. The term with $a_6$ enters only at level twelve. We use $[x^n]$ for coefficient extraction.

With $E$ at infinity, put $D=[w(w-x)(w-1)x(x-1)]^2$ and write
\begin{equation}\label{fiveansatz}
 G(w,x)=F(E_\infty,W(w),W(0),W(x),W(1))=\frac{B(w,x)}{D^9}.
\end{equation}
Before choosing the positions $0,1$, $D$ is the square of the product of all six differences among the four finite points. Each pair of $W$'s has pole order at most eighteen. The factor $D^9$ clears all these poles and has degree $108$. A dilation contributes weight $10-4\cdot9$ to $G$ because $E$ is at infinity. Thus $B$ is the restriction of a symmetric, translation-invariant homogeneous polynomial of degree $108+10-4\cdot9=82$. A generic pair can be sent to $0,1$ by an affine transformation, so this restriction retains the entire polynomial.

We first count the possible numerators. Subtract the mean of the four positions and let $\sigma_j$ be the elementary symmetric functions of the centered positions. Then $\sigma_1=0$. In even degree $\sigma_3$ must occur to an even power, so the ring in question is freely generated by $\sigma_2,\sigma_4,\sigma_3^2$. We use an equivalent set of generators tailored to the collision limits,
\[
 U=-\frac{8}{3}\sigma_2,\qquad V=\sigma_2^2+12\sigma_4,\qquad
 H=\sigma_2^3-36\sigma_2\sigma_4+\frac{27}{2}\sigma_3^2 .
\]
In the chosen frame, set $\lambda=w(x-1)$ and $\mu=x-w$. Then
\[
 U=w^2+x^2+1-\frac{2}{3}(wx+w+x),\qquad V=\lambda^2-\lambda\mu+\mu^2,
\]
\[
 H=\frac{1}{2}(\lambda+\mu)(2\lambda-\mu)(\lambda-2\mu),\qquad
 V^3-H^2=\frac{27}{4}D .
\]
Here $U,V,H$ have degrees $2,4,6$ and $D$ has degree twelve in the original four positions. The last identity lets us trade pairs of factors of $H$ for powers of $V$ and $D$. Dividing the degree constraint by two gives a basis of 161 elements at degree 82,
\begin{equation}\label{fivebasis}
 B_{a,k}=U^a V^b H^\epsilon D^k,\qquad
 a+2b+3\epsilon+6k=41,\qquad \epsilon\in\{0,1\}.
\end{equation}
The indices $a,k$ determine $b,\epsilon$ uniquely when they exist. Each element has degree $41+a$ in $w$. At this degree the coefficient as a polynomial in $x$ has vanishing order $2k$ at zero. Indeed the leading coefficients in $w$ of $U,V,H$ are all nonzero at $x=0$, and that of $D$ is $x^2(x-1)^2$. For fixed $a$ the orders $2k$ are distinct, so the top degree cannot cancel among those terms.

We can now impose the pole bound at infinity. Since $E$ and $W$ have unequal weights, the vacuum family is absent from their OPE. The first allowed primary is $W$, of weight nine. The large-$w$ power is therefore at most $w^{10-9-9}=w^{-8}$. As $\deg_w D^9=54$, this requires $\deg_w B\leq46$. The independence of the leading terms just proved gives exactly $a\leq5$, leaving 41 basis elements. Permutation symmetry imposes the same bound at each of the four finite points.

\subsection{Solving the two boundary conditions}

Every stable split separates a pair from a triple. The pair can be $EW$ or $WW$ up to permutation. The costs on the two sides are $1+e$ and $3$ for $EW$, and $2$ and $2+e$ for $WW$. Thus \eqref{length} gives jet lengths eleven and ten, respectively. We use $w\to\infty$ for the first collision and $w\to0$ for the second. These conditions fix the highest and lowest powers of $w$ in the same numerator.

\paragraph{The pair containing the weight-ten field.}
The $EW$ jet reaches weight ten. Its possible primary terms there vanish. The coefficient of $EWE$ is zero by exchange of the two identical $E$ fields since $10+9+10$ is odd. To check the coupling to the projected pair, consider the lower function $F(E,W,W,W)$. On every split its vacuum term vanishes by $F(E,W)=0$ and the weight-nine branch vanishes by $F(W,W,W)=0$. These exhaust its prescribed orders. Since $e<3$, no leg dominates, so the zero free part gives the zero function. Projecting its $WW$ pair gives zero for $EWP$.

We therefore need only the weight-nine branch through its first descendant. In the frame at infinity, $\langle E|W(w)L_{-1}|W\rangle=-\partial_w w^{-8}=8w^{-9}$. Dividing by the level-one norm $2\cdot9$ fixes the coefficient $4/9$. Moving the translation across the other fields gives
\[
 G(w,x)=w^{-8}\left(F_4(x)+\frac{4}{9w}
 \left((x^2-x)\partial_x+18x\right)F_4(x)+O(w^{-2})\right).
\]
In detail, the bra with one positive mode gives $D_1$ at the remaining positions $0,x,1$. The derivatives at $x$ and $1$ reduce by homogeneity of degree $-18$ to the displayed operator. Multiplying back the denominator contributes $-18(x+1)A$ at the next order. Thus
\begin{equation}\label{fivehigh}
 [w^{46}]B=A,\qquad [w^{45}]B=\frac{4}{9}(x^2-x)A'-(26x+10)A .
\end{equation}
The coefficient of $w^{46}$ comes only from $a=5$. Solve for those coefficients and subtract their contribution to $w^{45}$, which then determines the terms with $a=4$. Within either row we use the powers $x^{2k}$ in ascending order, by the leading-term property of \eqref{fivebasis}. This gives $7+6=13$ pivots. Substitution checks the remaining powers of $x$ in both rows.

\paragraph{The pair of identical weight-nine fields.}
At $w=0$ the jet reaches weight nine. Only the vacuum family contributes because $F(W,W,W)=0$. We must track its descendants through one \emph{additional} level to subtract them from the weight-ten projection at the end.

For a vacuum partition $I$ let $d_I(h)$ denote the product defining $d_I$ after \eqref{fourpoint} with $9$ replaced by $h$. Let $M_I(x)$ be the matrix element of this vacuum descendant at the origin against $E_\infty,W(x),W(1)$. Move $L_{-k}$ to the finite exterior points $x,y$ by the Ward identity. Homogeneity of degree $-8-|I|$, where $|I|$ is the sum of the parts, eliminates $\partial_y$ before setting $y=1$. This gives
\[
 M_\varnothing=(x-1)^{-8},\qquad
 M_{(k,I)}=\left((x-x^{1-k})\partial_x+8+|I|+9(k-1)(1+x^{-k})\right)M_I .
\]
In particular $(x-1)^8 M_I$ is a Laurent polynomial. At level $n$ the inverse Gram matrix pairs the couplings on the $WW$ side with these exterior matrix elements \cite{CCY}. With the translation null state removed, the vacuum contribution is
\[
 \mathcal V_n(x)=\sum_{|I|=n}(G_{0,n}^{-1}d(9))_I M_I(x),\qquad \mathcal V_1=0 .
\]
Define the denominator after extracting the collision pole, $Q=D^9/w^{18}$, and multiply it by the vacuum series through level ten,
\[
 Q(w,x)=(w-x)^{18}(w-1)^{18}x^{18}(x-1)^{18},\qquad
 L(w,x)=Q(w,x)\sum_{n=0}^{10}w^n\mathcal V_n(x),
\]
but impose only the equations
\begin{equation}\label{fivelow}
 [w^i]B=[w^i]L,\qquad 0\leq i\leq9 .
\end{equation}

The lowest $w$ degree of $B_{a,k}$ is $2k$. At that degree its lowest $x$ exponent is $41-a-2k$, as follows by setting $w=0$ in $U,V,H,D/w^2$. For each $k=0,\ldots,4$ use the row $i=2k$ and take $a=3,2,1,0$ in that order. This supplies 20 more pivots. Check both the entire even row and the next odd row before advancing $k$. All coefficients agree, including those unused in the elimination.

The two conditions thus have combined rank $13+20=33$ on the 41-dimensional space. The eight unused basis elements have $0\leq a\leq3$ and $k=5,6$. Their $w$ degrees lie between 10 and 44, so neither condition sees them. They span the entire kernel. The construction in the main text selects a particular extension by fixing a linear splitting. We next check what all extensions have in common.

\subsection{The first unprescribed coefficient}

Only now do we subtract the level-ten vacuum contribution. The weight-nine family is absent from this channel. Let $P$ denote the remaining primary projection of $WW$, leaving open whether it is nonzero. By \eqref{fivelow} the difference $B-L$ starts at order at least ten in $w$. Consequently only the constant term $Q(0,x)=x^{36}(x-1)^{18}$ of the denominator enters the projection,
\begin{equation}\label{fiveproj}
 G_P(x)=[w^{10}](w^{18}G)-\mathcal V_{10}(x)
       =\frac{N(x)}{x^{36}(x-1)^{18}},\qquad N=[w^{10}](B-L).
\end{equation}
There are two useful tests of $G_P$. The collision at $x=0$ probes the original self-pairing $K$, whereas at $x=1$ the two remaining $W$'s can fuse to the identity and expose the pairing of $P$ with $E$. Direct calculation gives $[x^j]N=0$ outside $26\leq j\leq46$ and
\begin{equation}\label{fivevalues}
 [x^{26}]N=[x^{46}]N=K,\qquad
 [x^{27}]N=[x^{45}]N=-\frac{130}{9}K,\qquad N(1)=1 .
\end{equation}
In the $x\to0$ channel the expansion is $Kx^{-10}(1+32x/9)+O(x^{-8})$. The coefficient $32/9$ comes from the translation coefficient $4/9$ in $WP$ times the derivative $8$ of the remaining three-point function. Restoring $(x-1)^{18}$ gives $32/9-18=-130/9$. At $x=1$ we check all ten prescribed coefficients.
\begin{equation}\label{fivevac}
 [u^n]\,u^{18}G_P(1+u)=(-1)^n d(10)^{\mathsf T}G_{0,n}^{-1}d(9),
 \qquad 0\leq n\leq9 ,
\end{equation}
with zero at $n=1$. The sign follows by translating the collision point to zero, which places the other finite insertion at $-1$. Each level $n$ then contributes the factor $(-1)^n$.

The dependence on the extension can be determined exactly. Adding $B_{a,6}$ to $B$ leaves $N$ unchanged since its lowest degree in $w$ is twelve. For $0\leq a\leq3$, adding $B_{a,5}$ changes $N$ by
\begin{equation}\label{fivekernel}
 \Delta_a N=x^{31-a}(x-1)^{10}\left(1-\frac{2}{3} x+x^2\right)^a .
\end{equation}
Indeed at $w=0$ one has $V=x^2$, $H=x^3$ and $D/w^2=x^4(x-1)^2$ by continuity. Substituting in \eqref{fivebasis} proves \eqref{fivekernel}. These four variations are independent by their distinct orders at zero. They have support in degrees 28 through 44 and vanish to order ten at one.

Here is a finite check of \eqref{fivevalues} and \eqref{fivevac} for the full family of solutions. Set all eight kernel coordinates to zero. The pivot matrix in \eqref{fivehigh} and \eqref{fivelow} is independent of $K,a_6$ and the prescribed data are affine in them. It therefore suffices to perform the elimination for $(K,a_6)=(0,0),(1,0),(0,1)$. Restoring the kernel directions leaves the tested coefficients unchanged by \eqref{fivekernel}.

In particular, $N(1)=1$ is the coefficient of the vacuum pole at $x=1$ and equals the pairing of $P$ with $E$. It remains one when $K=0$. Thus $P$ is nonzero and supplies exactly the contribution needed in the seven-point comparison. At $x=0$ the answer retains the earlier four-point choice $K$. This is consistent with Lemma~\ref{descent}, which fixes how a short list pairs with a longer list once the earlier data are given. The calculation tests this particular channel independently of the all-point induction.

\end{document}